\documentclass[]{pasj02}

\Received{2026/09/29}
\Accepted{2026/12/19}

\makeatletter
\renewcommand*{\ps@firstpage}{%
  \ps@empty
  \renewcommand*{\@oddhead}{%
    \vtop{\hsize\textwidth \rhfont \raggedright
      This is a pre-copyedited, author-produced version of an article accepted for publication in\par
      ``\textit{Publications of the Astronomical Society of Japan}'' following peer review.\par
    }}%
  \renewcommand*{\@oddfoot}{%
    \historyfont
    \textbf{Received:} \@make@formatted@date\rdate
    \qquad \textbf{Accepted:} \@make@formatted@date\adate\hfil}%
  \let\@evenhead\@oddhead
  \let\@evenfoot\@oddfoot}
\makeatother

\usepackage{multirow}
\usepackage{url}
\usepackage{placeins}
\usepackage{stfloats}
\providecommand{\href}[2]{#2}
\providecommand{\nolinkurl}[1]{\url{#1}}

\begin{document}

\title{
Investigating the progenitor of Kepler's supernova remnant with Resolve aboard XRISM
}



\author{
  Yoshiaki Kanemaru\altaffilmark{{1,}}\footnotemark[*], Satoru Katsuda\altaffilmark{2}, Koji Mori\altaffilmark{3}, Yuken Ohshiro\altaffilmark{4}, Shing-Chi Leung\altaffilmark{5,6}, Aya Bamba\altaffilmark{7,8,9}, Toshiki Sato\altaffilmark{10}, Liyi Gu\altaffilmark{11}, Shinya Yamada\altaffilmark{12}, Hiroyuki Uchida\altaffilmark{1,13}, F. Scott Porter\altaffilmark{14}, Brian J. Williams\altaffilmark{14}, Jacco Vink\altaffilmark{15}, Hiromasa Suzuki\altaffilmark{3}, Takaaki Tanaka\altaffilmark{16}, Keisuke Tamura\altaffilmark{14,17}, Yukikatsu Terada\altaffilmark{2,1}, Isamu Hatsukade\altaffilmark{3}, Paul P. Plucinsky\altaffilmark{18}, Shigeo Yamauchi\altaffilmark{19}, Osuke Akita\altaffilmark{2}, Iroha Ichiseki\altaffilmark{7}, Nao Kominato\altaffilmark{12}, Reo Takemoto\altaffilmark{3}, Leïla Godinaud \altaffilmark{20} and Hiroshi Tsunemi\altaffilmark{21}
}

\altaffiltext{1}{Institute of Space and Astronautical Science (ISAS), Japan Aerospace Exploration Agency (JAXA), 3-1-1 Yoshinodai, Chuo-ku, Sagamihara, Kanagawa 252-5210, Japan}
\altaffiltext{2}{Department of Physics, Saitama University, 255 Shimo-Okubo, Sakura, Saitama, Saitama 338-8570, Japan}
\altaffiltext{3}{Faculty of Engineering, University of Miyazaki, 1-1 Gakuen-kibanadai-nishi, Miyazaki, Miyazaki 889-2192, Japan}
\altaffiltext{4}{RIKEN Pioneering Research Institute (PRI), 2-1 Hirosawa, Wako, Saitama 351-0198, Japan}
\altaffiltext{5}{Department of Physics, SUNY Polytechnic Institute, 100 Seymour Road, Utica, NY 13502, USA}
\altaffiltext{6}{Kavli Institute for the Physics and Mathematics of the Universe (WPI), The University of Tokyo Institutes for Advanced Study, The University of Tokyo, Kashiwa, Chiba 277-8583, Japan}
\altaffiltext{7}{Department of Physics, The University of Tokyo, 7-3-1 Hongo, Bunkyo-ku, Tokyo 113-0033, Japan}
\altaffiltext{8}{Research Center for the Early Universe, School of Science, The University of Tokyo, 7-3-1 Hongo, Bunkyo-ku, Tokyo 113-0033, Japan}
\altaffiltext{9}{Trans-Scale Quantum Science Institute, The University of Tokyo, 7-3-1 Hongo, Bunkyo-ku, Tokyo 113-0033, Japan}
\altaffiltext{10}{School of Science and Technology, Meiji University, 1-1-1 Higashi-Mita, Tama-ku, Kawasaki, Kanagawa 214-8571, Japan}
\altaffiltext{11}{SRON Netherlands Institute for Space Research, Niels Bohrweg 4, 2333 CA Leiden, The Netherlands}
\altaffiltext{12}{Department of Physics, Rikkyo University, 3-34-1 Nishi Ikebukuro, Toshima-ku, Tokyo 171-8501, Japan}
\altaffiltext{13}{Department of Physics, Kyoto University, Kitashirakawa Oiwakecho, Sakyo-ku, Kyoto, Kyoto 606-8502, Japan}
\altaffiltext{14}{NASA/Goddard Space Flight Center, Greenbelt, MD 20771, USA}
\altaffiltext{15}{Anton Pannekoek Institute, the University of Amsterdam, Postbus 94249, 1090 GE Amsterdam, The Netherlands}
\altaffiltext{16}{Department of Physics, Konan University, 8-9-1 Okamoto, Kobe, Hyogo 658-8501, Japan}
\altaffiltext{17}{Department of Astronomy, University of Maryland, 4296 Stadium Dr., College Park, MD 20742-2421, USA}
\altaffiltext{18}{Center for Astrophysics, Harvard-Smithsonian, 60 Garden Street, Cambridge, MA 02138, USA}
\altaffiltext{19}{Department of Physics, Nara Women's University, Kitauoya-nishimachi, Nara, Nara 630-8506, Japan}
\altaffiltext{20}{AIM, CEA Saclay, Université Paris-Saclay, 91191 Gif-sur-Yvette Cedex, France}
\altaffiltext{21}{Department of Earth and Space Science, Osaka University, 1-1 Machikaneyama, Toyonaka 560-0043, Osaka, Japan}
\email{kanemaru.yoshiaki@jaxa.jp}


\maketitle
\begin{abstract}
Kepler's supernova remnant (SNR), originating from the Type~Ia supernova observed in 1604, provides an important laboratory for studying Type~Ia progenitor systems and explosion scenarios.
During the Performance Verification phase in 2024, we observed this remnant with the Resolve instrument aboard XRISM.
Its high spectral resolution and low instrumental background enabled measurements of Cr~K$\alpha$, Mn~K$\alpha$, Fe~K$\alpha$ and K$\beta$, and Ni~K$\alpha$ emission lines in the 5--8~keV band.
The centroid energies of these lines are consistent with a low-ionization plasma rich in iron-group elements (IGEs), with an ionization timescale of $\lesssim 1\times10^{10}\ \mathrm{cm^{-3}\,s}$.
The 1.7--12~keV spectrum is well reproduced by a model consisting of a non-thermal continuum and two non-equilibrium ionization plasma components with distinct ionization states, namely a more highly ionized plasma rich in intermediate-mass elements (IMEs) and a low-ionization IGE-rich plasma.
From the best-fit abundances of this low-ionization IGE-rich plasma, we derive logarithmic mass ratios relative to solar of \([\mathrm{Cr}/\mathrm{Fe}] = -0.23^{+0.21}_{-0.40}\), \([\mathrm{Mn}/\mathrm{Fe}] = 0.35^{+0.12}_{-0.15}\), and \([\mathrm{Ni}/\mathrm{Fe}] = 0.02^{+0.09}_{-0.11}\).
Comparison with nucleosynthesis models favors near-Chandrasekhar-mass delayed-detonation explosions with central densities of $\rho_{\rm c}\sim3$--$5\times10^{9}~\mathrm{g\,cm^{-3}}$ and solar to moderately supersolar progenitor metallicities.
The observed mass ratios and Mn ionization state are difficult to reproduce with some sub-Chandrasekhar-mass models that can yield supersolar Mn/Fe but also predict high Cr/Fe, or with models that attribute the Mn emission to ejecta as highly ionized as the IME-rich ejecta.

\end{abstract}

\section{Introduction}

Type Ia supernovae (SNe~Ia) are thermonuclear explosions of carbon--oxygen (CO) white dwarfs and are key drivers of galactic chemical evolution, producing a large fraction of the iron-group elements (IGEs) in the Universe \citep{maoz2014,ruiter2025}.
Despite their importance, including their role as distance indicators, the nature of SN~Ia progenitor and its explosion scenario remain unsettled.
A fundamental distinction among SN~Ia explosions is whether they occur near the Chandrasekhar mass, $\mathrm{M}_{\rm Ch}$, or at sub-$\mathrm{M}_{\rm Ch}$.
Explosions in these two mass regimes differ in central density and electron-capture processing, leading to different degrees of neutronization and hence distinct IGE abundance patterns \citep{leung2023}.
The higher central densities reached in near-$\mathrm{M}_{\rm Ch}$ explosions enable electron captures during burning, which further increase neutronization and thus decrease the electron fraction $Y_e$, enhancing the final yields of neutron-rich IGE isotopes such as $^{55}$Mn \citep{seitenzahl2013,leung2018}.
The neutron excess can also be imprinted by the progenitor metallicity through the abundance of neutron-rich isotopes such as $^{22}$Ne in the pre-explosion white dwarf, biasing the nucleosynthetic yields toward more neutron-rich species \citep{timmes2003}.

Observationally, IGE mass ratios enable tests of these yield differences.
The Mn-to-Cr mass ratio (hereafter ${\rm Mn}/{\rm Cr}$, with the same notation for other element mass ratios) has been proposed as a tracer of progenitor metallicity because the final yields of Mn and Cr outside the neutron-rich nuclear statistical equilibrium (NSE) region exhibit different sensitivities to the neutron excess \citep{badenes2008}.
More generally, ratios involving stable IGEs, such as ${\rm Mn}/{\rm Fe}$ and ${\rm Ni}/{\rm Fe}$, can probe the degree of neutronization and thus help distinguish near-$\mathrm{M}_{\rm Ch}$ explosions, in which low-$Y_e$ species are enhanced, from sub-$\mathrm{M}_{\rm Ch}$ explosions, in which they are relatively suppressed \citep{yamaguchi2015,ohshiro2021a}.
X-ray spectroscopy of Type~Ia supernova remnants (SNRs) offers a direct route to measuring these ratios, because their optically thin spectra contain emission lines of IGEs and intermediate-mass elements (IMEs) in the shocked ejecta and thus trace the nucleosynthetic outcome of the explosion.

Kepler's SNR, also known as SN~1604, is a valuable target for this study. It is widely regarded as the young remnant of a Type~Ia event interacting with dense circumstellar material (CSM), indicating a complex progenitor environment \citep{vink2016}.
Based on the CSM interaction and other evidence, this remnant has long been regarded as a promising single-degenerate (SD) candidate, in which a CO white dwarf grows toward $\mathrm{M}_{\rm Ch}$ via accretion from a non-degenerate companion \citep{nomoto1984}, while the absence of an identified surviving companion \citep{kerzendorf2014,sato2017} has also left the core-degenerate (CD) scenario, in which a white dwarf merges with the CO core of an asymptotic giant branch star during or shortly after common-envelope evolution, potentially producing a near- or super-$\mathrm{M}_{\rm Ch}$ explosion, as a viable alternative \citep{ilkov2012,chiotellis2020}.

For Kepler's SNR, early X-ray spectroscopy with EXOSAT/ME and Ginga/LAC revealed an intense Fe~K line blend, and the Ginga measurement of its centroid indicated non-equilibrium ionization (NEI) conditions \citep{smith1989,hatsukade1990}.
Subsequent CCD spectroscopy with ASCA/SIS identified not only Fe~K blends but also He-like and H-like lines from Mg--Ca ions, and showed that the ejecta abundance ratios favored a Type~Ia origin \citep{kinugasa1999}.
Later CCD imaging and spectroscopy provided a more spatially resolved view: XMM-Newton/EPIC radial profiles provided evidence for broad ejecta stratification, with Si K, Fe L, and Fe K emission peaking at progressively smaller radii \citep{cassam-chenai2004}, while Chandra/ACIS detected Fe L emission across much of the remnant, associated it with shocked ejecta, and identified a few CSM-like regions with near-solar O/Fe \citep{reynolds2007}.
Chandra/ACIS detected Cr K emission \citep{yang2009}, and Suzaku/XIS observations detected K-shell emission from Cr, Mn, Fe, and Ni \citep{yang2013,park2013}.
The Suzaku ${\rm Mn}/{\rm Cr}$ ratio suggested a supersolar progenitor metallicity \citep{park2013}; a later analysis showed that element mass ratios in this remnant can constrain explosion scenarios, provided that systematic uncertainties are carefully accounted for \citep{holland-ashford2023}.
Further improvements in element mass-ratio measurements require high-resolution spectroscopy beyond CCD capabilities and a low instrumental background that minimally affects line-flux measurements of Fe-peak elements.

The X-Ray Imaging and Spectroscopy Mission, XRISM \citep{tashiro2025}, carries the Resolve instrument, which consists of a $6\times6$ microcalorimeter array and an X-ray Mirror Assembly and includes an anti-coincidence detector for charged-particle background rejection.
The performance requirements for Resolve are an energy resolution of $\leq7$~eV FWHM at 6~keV and a non-X-ray background (NXB) level of $\leq2\times10^{-3}$~count~s$^{-1}$~keV$^{-1}$ per array \citep{kelley2025,ishisaki2025}.
The corresponding in-orbit values are approximately 4.5~eV and $6.6\times10^{-4}$~count~s$^{-1}$~keV$^{-1}$ per array for the NXB continuum \citep{kelley2025}.
These capabilities allow Resolve to accurately measure the line centroids, widths, and fluxes of the Cr, Mn, Fe, and Ni K-shell emission features.

In this paper, we present high-resolution X-ray spectroscopy of Kepler's SNR with XRISM/Resolve, derive IGE mass ratios, and interpret those mass ratios in the context of SN~Ia nucleosynthesis. By comparing the inferred IGE mass ratios with those predicted by SN~Ia nucleosynthesis models that include density-dependent electron capture and metallicity-dependent neutron excess, we probe the progenitor metallicity and explosion regime.

\section{Observation and data reduction}
\begin{figure}[!t]
  \begin{center}
    \includegraphics[width=0.8\linewidth]{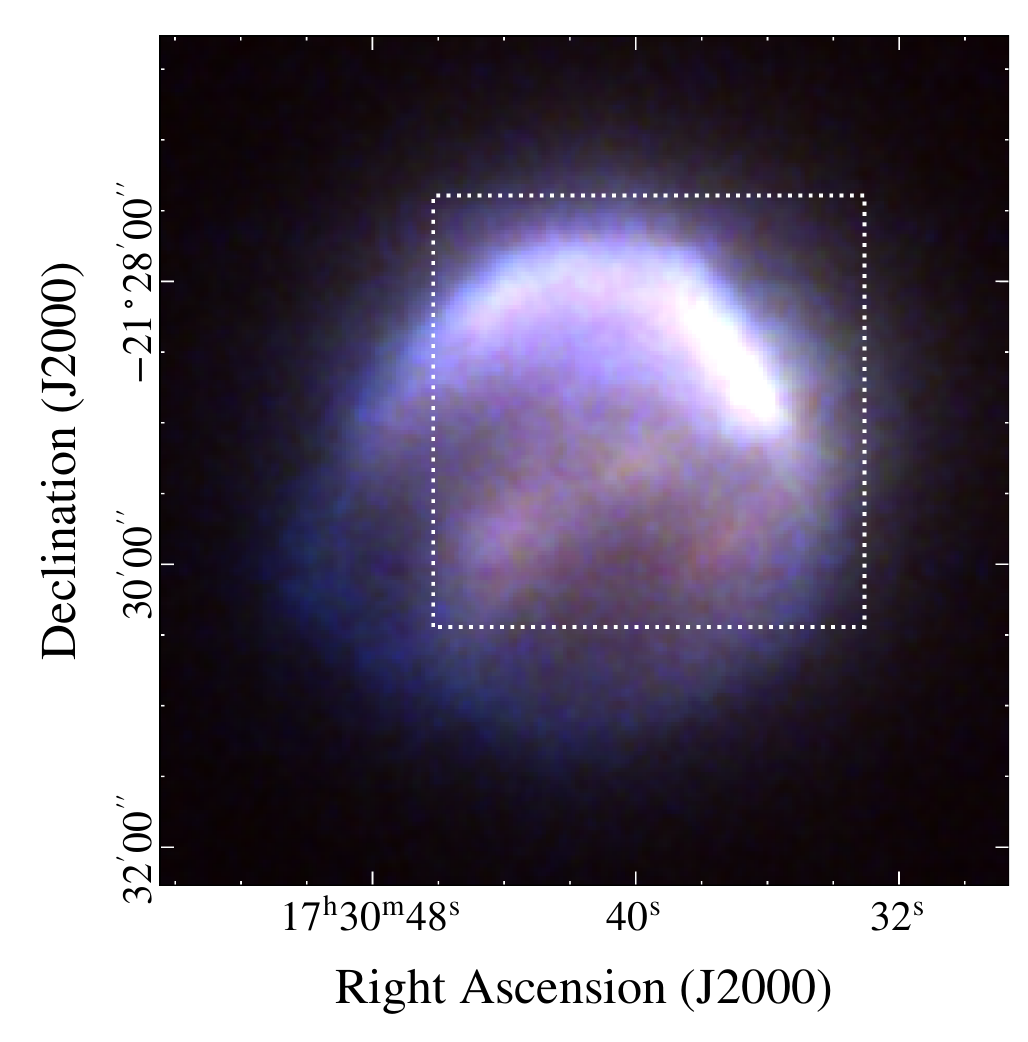}
  \end{center}
  \caption{Three-band image of Kepler's SNR obtained by Xtend (red: 0.4--1.2 keV, green: 1.2--2.0 keV, and blue: 2.0--13 keV). The white dashed square indicates the Resolve field of view (FoV). The position of the absent corner pixel is at the lower right of the FoV in the first observation and at the upper left in the second observation. The image was obtained by combining data from the two observations after interpolation of the charge-injection lines (Section~2).}
  \label{fig:kepler_image}
\end{figure}

During the Performance Verification (PV) phase, XRISM observed Kepler's SNR twice.
Table~\ref{tab:obslog} summarizes the XRISM observations and the Resolve exposures.
The Kepler's SNR observation was split because a Target-of-Opportunity observation of 4U~1630$-$472 (Obs.\ ID 900001010) was scheduled.
The first observation began the slew to the target at 2024-02-17 (UTC), and the second began the slew at 2024-08-21 (UTC).
The interval between the two observations was approximately 0.51 yr.
The combined net exposure time of Resolve was 142 ksec.

\begin{table}[!t]
  \centering
  \tbl{XRISM observations used in this work}{%
  \begin{tabular}{cccccccc}
    \hline
    Obs.\ ID & Exposure\footnotemark[$*$]    & RA    & Dec   & Roll \\
            & (ksec)      & (deg) & (deg) & (deg) \\
    \hline
    300005010 & 53.4 & 262.6650 & $-21.4820$ & 90.0000 \\
    300005020 & 88.8 & 262.6650 & $-21.4820$ & 270.0000 \\
    \hline
  \end{tabular}
  }
  \begin{tabnote}
  \footnotemark[$*$] Net exposure for Resolve after standard screening.
  \end{tabnote}
  \label{tab:obslog}
\end{table}

Figure~\ref{fig:kepler_image} presents a three-band image obtained with Xtend aboard XRISM \citep{noda2025a,uchida2025}, where the white dashed outline indicates the Resolve field of view (FoV).
The Resolve FoV is centered on the northwestern part of the remnant and covers most of Kepler's SNR.
To maximize photon statistics and enable a straightforward combination of the two datasets, we adopted identical pointing coordinates for both observations. Although the roll angles differed by 180 deg, the observations were executed so that the Resolve FoVs overlap.
Using the attitude files, we evaluated the separation between the in-orbit attitude and the target attitude during the star-tracker-controlled intervals, and found it to be $<5$ arcsec for both observations, with a median separation of $<2$ arcsec.
Given the typical absolute control accuracy of Resolve of ~10 arcsec at the $3\sigma$ level \citep{kanemaru2025}, these offsets are sufficiently small compared to the 3.05~arcmin $\times$ 3.05~arcmin FoV of Resolve, indicating that the same sky region was effectively observed in both pointings.
We did not use the Xtend data for the spectral analysis in Section~3 because of systematic differences between the two observations. The charge-injection row position was changed between them \citep{suzuki2025a}, and the correction for charge transfer inefficiency was not sufficiently accurate at the time of our analysis. For visualization purposes in Figure~\ref{fig:kepler_image}, we interpolated the charge-injection lines in each observation and combined the two images in each energy band.

The Resolve's gain was calibrated in both observations using intermittent gain fiducial measurements with a $^{55}$Fe source, following the nominal gain tracking method \citep{porter2025}.
During the first observation, an ADR recycle was performed once. The filter-wheel $^{55}$Fe data did not show any anomalous gain variations.
From the Mn-K$\alpha$ lines obtained with the filter-wheel $^{55}$Fe source, we estimated an energy resolution (FWHM) of $4.41 \pm 0.07$ eV and $4.47 \pm 0.05$ eV for the first and second observations, respectively. The corresponding centroid shifts were $-0.01 \pm 0.03$ eV and $-0.04 \pm 0.02$ eV, with all errors at 90\% confidence. The observed count rate was ~0.3 cts~s$^{-1}$, well below 1 cts~s$^{-1}$, suggesting that source photons were detected almost entirely as high-resolution primary (Hp) grade.
After standard screening based on the pulse rise time and pixel-to-pixel coincidence criteria \citep{mochizuki2025b}, we extracted FoV spectra except for pixel 27 from the two observations and merged them.

The NXB spectrum was generated with \texttt{rslnxbgen}, applying geomagnetic cut-off rigidity (COR) weighting, from stacked night-Earth data with a total exposure of 785~ksec obtained between 2023 December 25 and 2024 April 15 \citep{porter2025}.
Both the source and background spectra were grouped with \texttt{ftgrouppha} using the optimal-binning scheme \citep{kaastra2016}, with the minimum number of counts per bin set to 1.

The redistribution matrix file (RMF) for the Hp grade was generated with \texttt{rslmkrmf} using the L-size option.
The ancillary response file (ARF) was generated with \texttt{xaarfgen}, adopting a 0.5--8.0~keV image obtained with Chandra as the spatial input.
The datasets, RMF, and ARF were processed with the HEASoft 6.34 \citep{heasarc2014}, applying calibration from XRISM CalDB 9 (Version 20240815).
Spectral fitting was performed with XSPEC~v12.15.1 \citep{arnaud1996} using AtomDB~v3.1.2 \citep{foster2012}, employing the C-statistic \citep{cash1979}.

\begin{figure}[!t]
  \begin{center}
    \includegraphics[width=\linewidth]{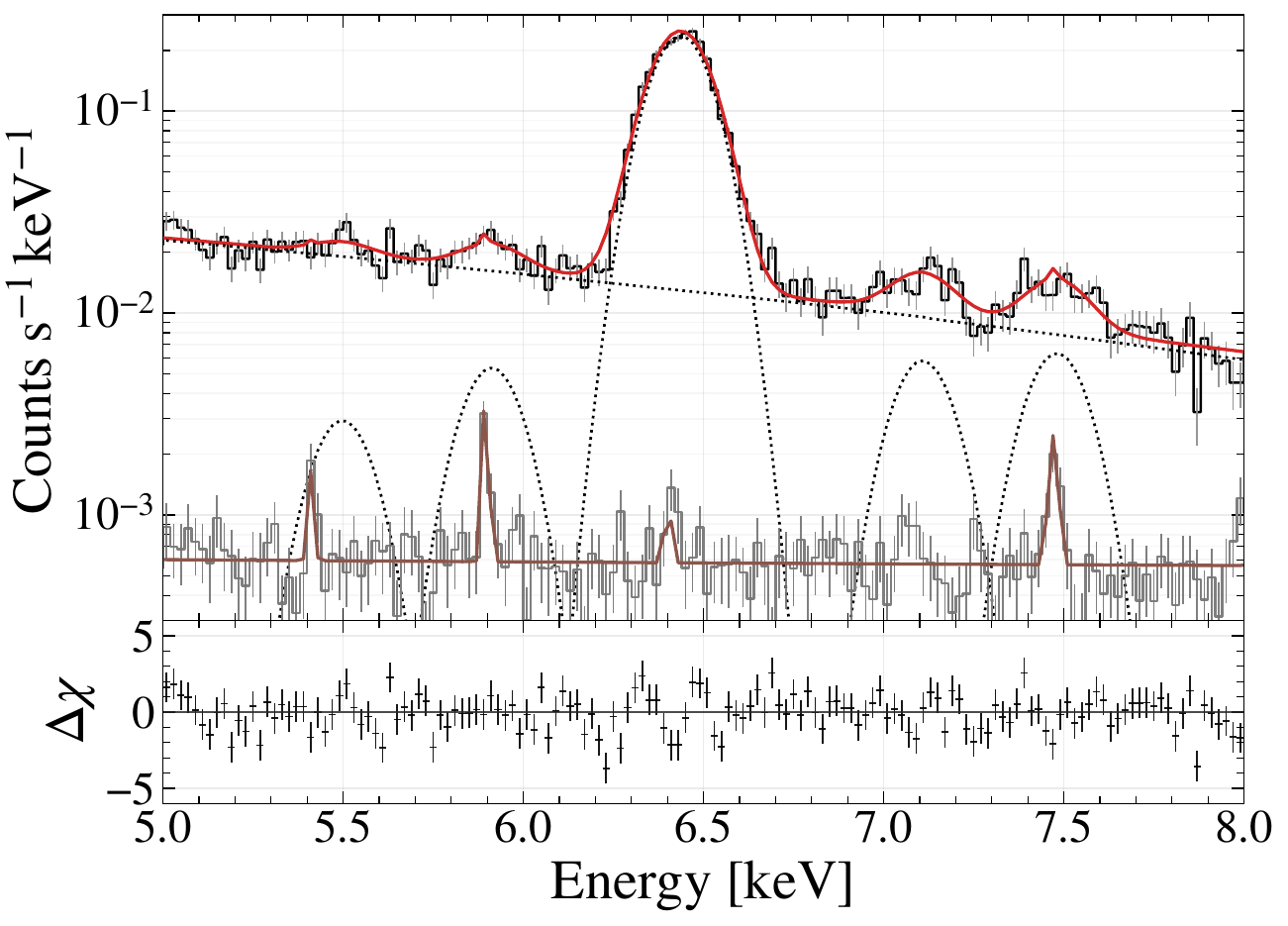}
  \end{center}
  \caption{Spatially integrated Resolve spectrum of Kepler's SNR in the 5--8~keV band, binned at 20~eV. The red curve shows the best-fit phenomenological model, and the black dotted curves show its continuum and Gaussian line components. The NXB spectrum (gray) and its best-fit model (brown) are also shown. The bottom panel shows the fit residuals.}
  \label{fig:spec_5_8keV}
\end{figure}

\begin{table}[!t]
  \tbl{Best-fit Parameters of Gaussian Models}{%
  \begin{tabular}{cccc}
  \hline
  Line       & Centroid Energy\footnotemark[$*$] & Flux\footnotemark[$*$] \\
             &  (keV)                          & ($10^{-6}\,\mathrm{ph\,cm^{-2}\,s^{-1}}$) \\
  \hline
  Cr-K$\alpha$ & $5.497\pm0.066$ & $4.1\pm2.8$ \\
  Mn-K$\alpha$ & $5.912\pm0.033$ & $7.3\pm2.6$ \\
  Fe-K$\alpha$ & $6.436\pm0.002$ & $318.5\pm6.9$ \\
  Fe-K$\beta$ & $7.109\pm0.026$ & $8.1\pm2.3$ \\
  Ni-K$\alpha$ & $7.482\pm0.025$ & $9.4\pm2.3$ \\
  \hline
  \end{tabular}}
  \begin{tabnote}
  \footnotemark[$*$] The errors are at 90\% confidence level.
  \end{tabnote}
  \label{tab:line_parameters}
  \end{table}

\section{Analysis and results}

\subsection{5--8~keV band spectrum}
We first analyzed the Resolve 5--8 keV band spectrum in order to detect K-shell emission lines from Cr, Mn, Fe, and Ni and to characterize the spectral features in this energy band.
Figure~\ref{fig:spec_5_8keV} shows the 5--8 keV spectrum integrated over the entire Resolve FoV. We fitted the spectrum with a phenomenological model consisting of a power-law continuum and five Gaussian components for the Cr, Mn, Fe, and Ni K$\alpha$ lines and the Fe K$\beta$ line.
During the fit, we tied the widths of all emission lines to be the same.
The NXB spectrum was fitted using a model that includes K$\alpha_{1}$ and K$\alpha_{2}$ lines of Cr, Mn, Fe, and Ni, whose intensities are much weaker compared to those observed in the source spectrum, using a diagonal response.
The best-fit NXB parameters were then fixed in the subsequent spectral analysis.

\begin{figure*}[!t]
  {\centering
    \begin{minipage}{0.98\linewidth}
      \centering
      \includegraphics[width=\linewidth]{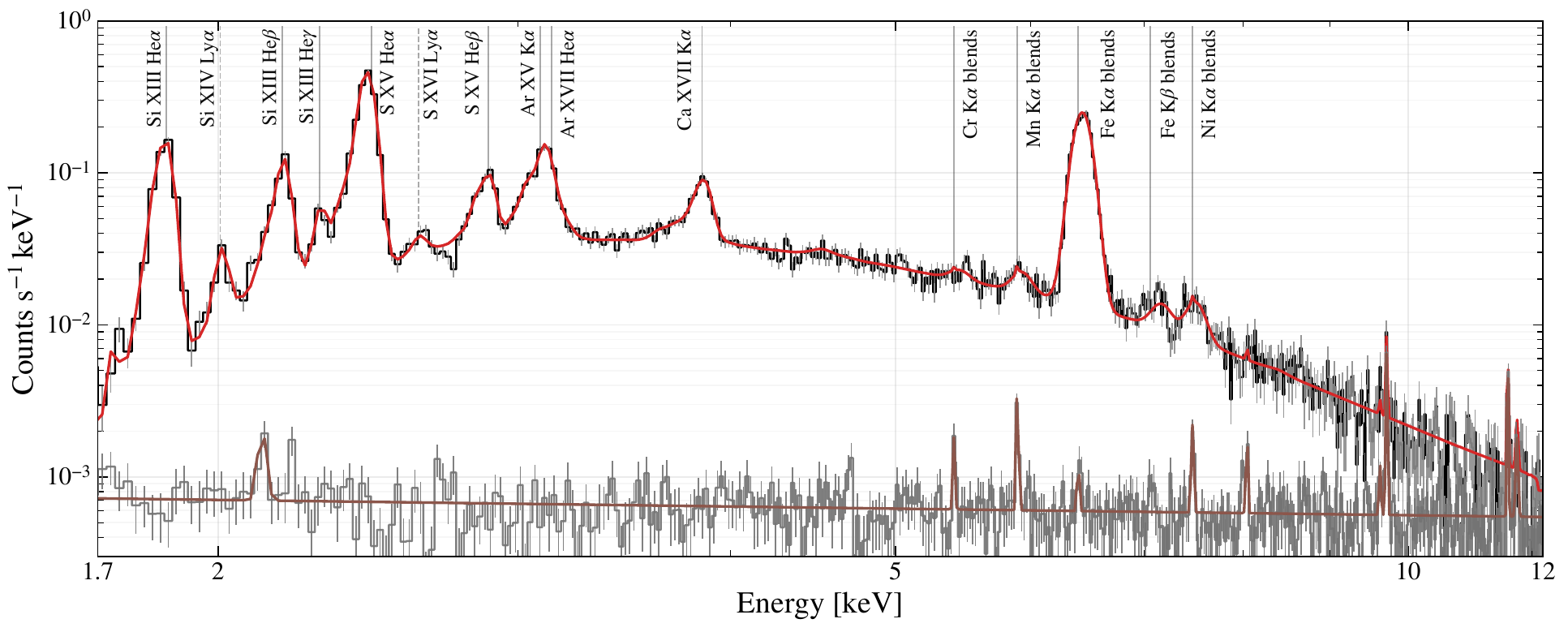}
    \end{minipage}\par
  }
  \caption{Spatially integrated Resolve spectra of Kepler's SNR and the NXB in the 1.7--12.0~keV band, binned at 20~eV. The colors denote the best-fit total of Model A plus NXB (red) and the NXB model (brown). Prominent source emission lines are annotated.}
  \label{fig:fullarray_spectrum_line_ids}
  {\centering
    \begin{minipage}{0.49\linewidth}
      \centering
      \includegraphics[width=\linewidth]{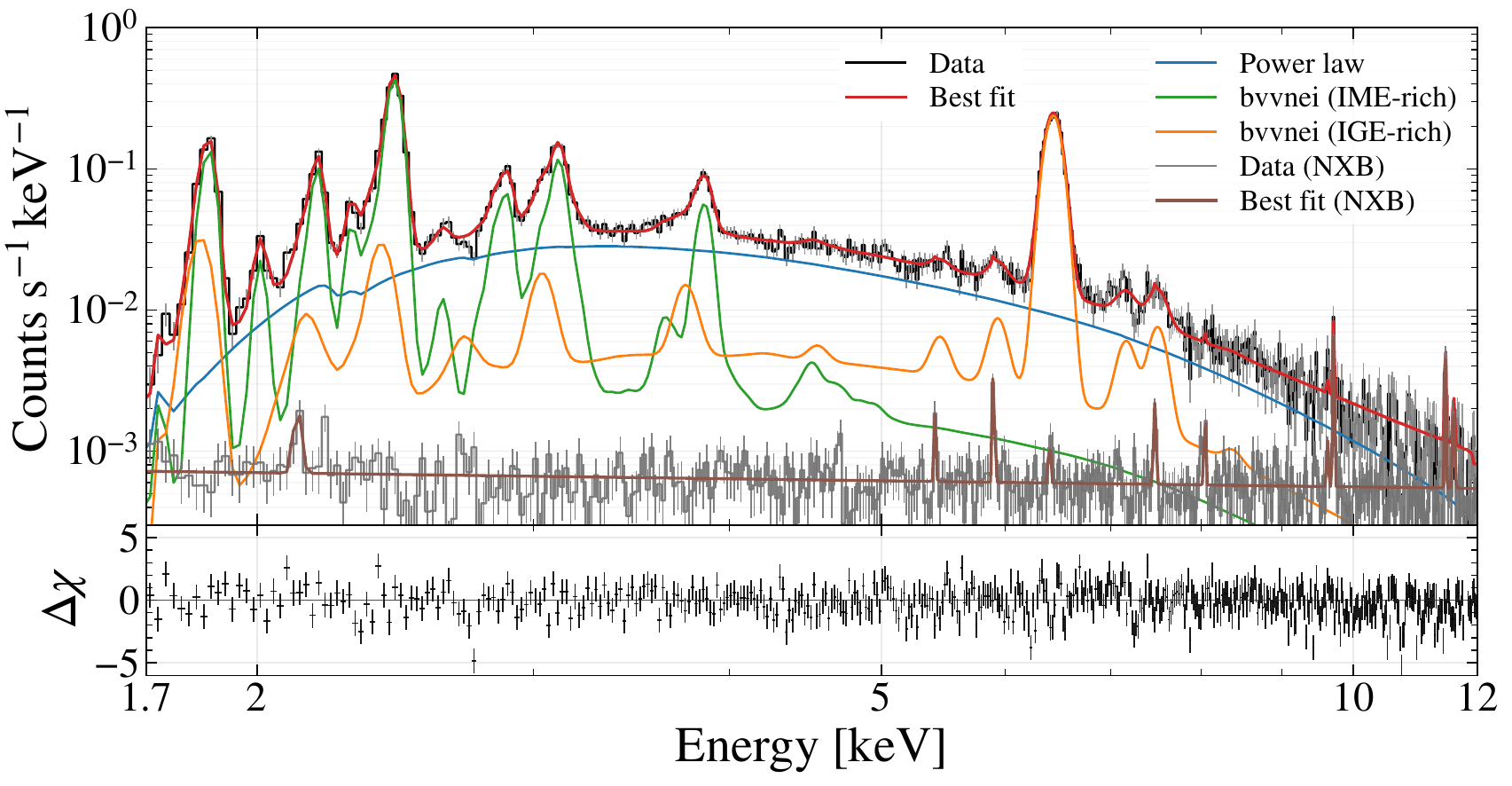}
    \end{minipage}\hfill
    \begin{minipage}{0.49\linewidth}
      \centering
      \includegraphics[width=\linewidth]{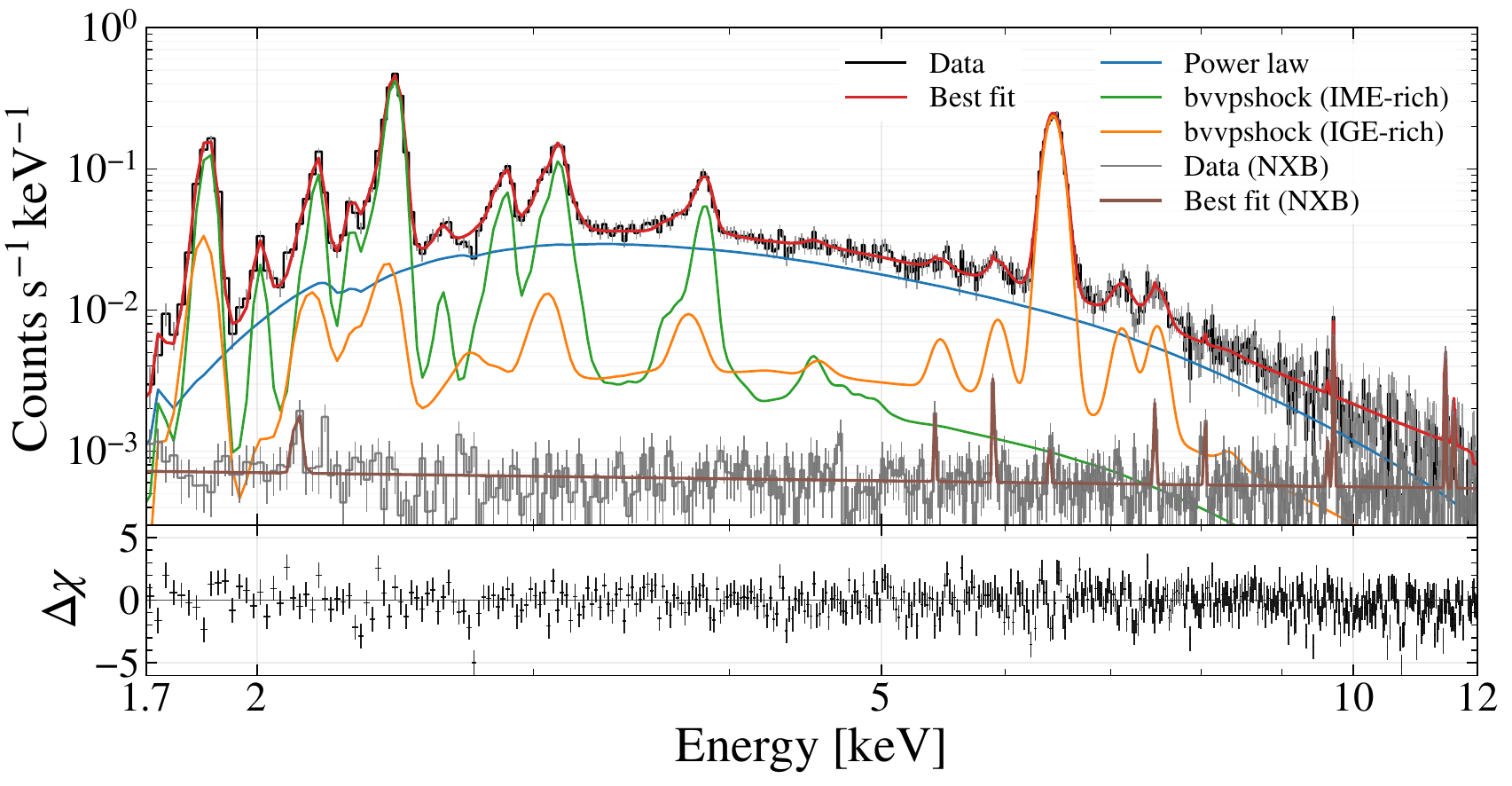}
    \end{minipage}\par
    \begin{minipage}{0.49\linewidth}
      \centering
      \includegraphics[width=\linewidth]{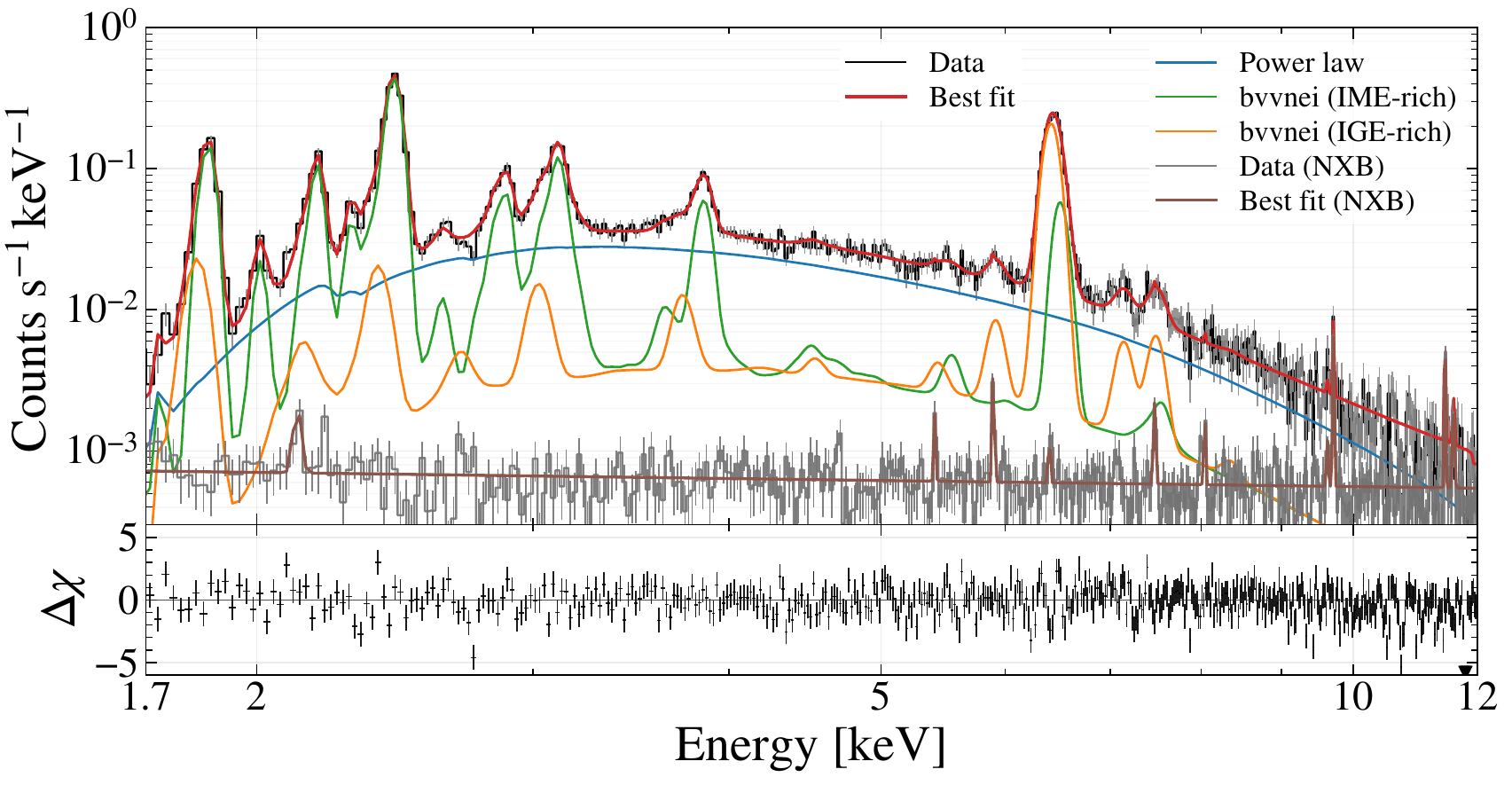}
    \end{minipage}\hfill
    \begin{minipage}{0.49\linewidth}
      \centering
      \includegraphics[width=\linewidth]{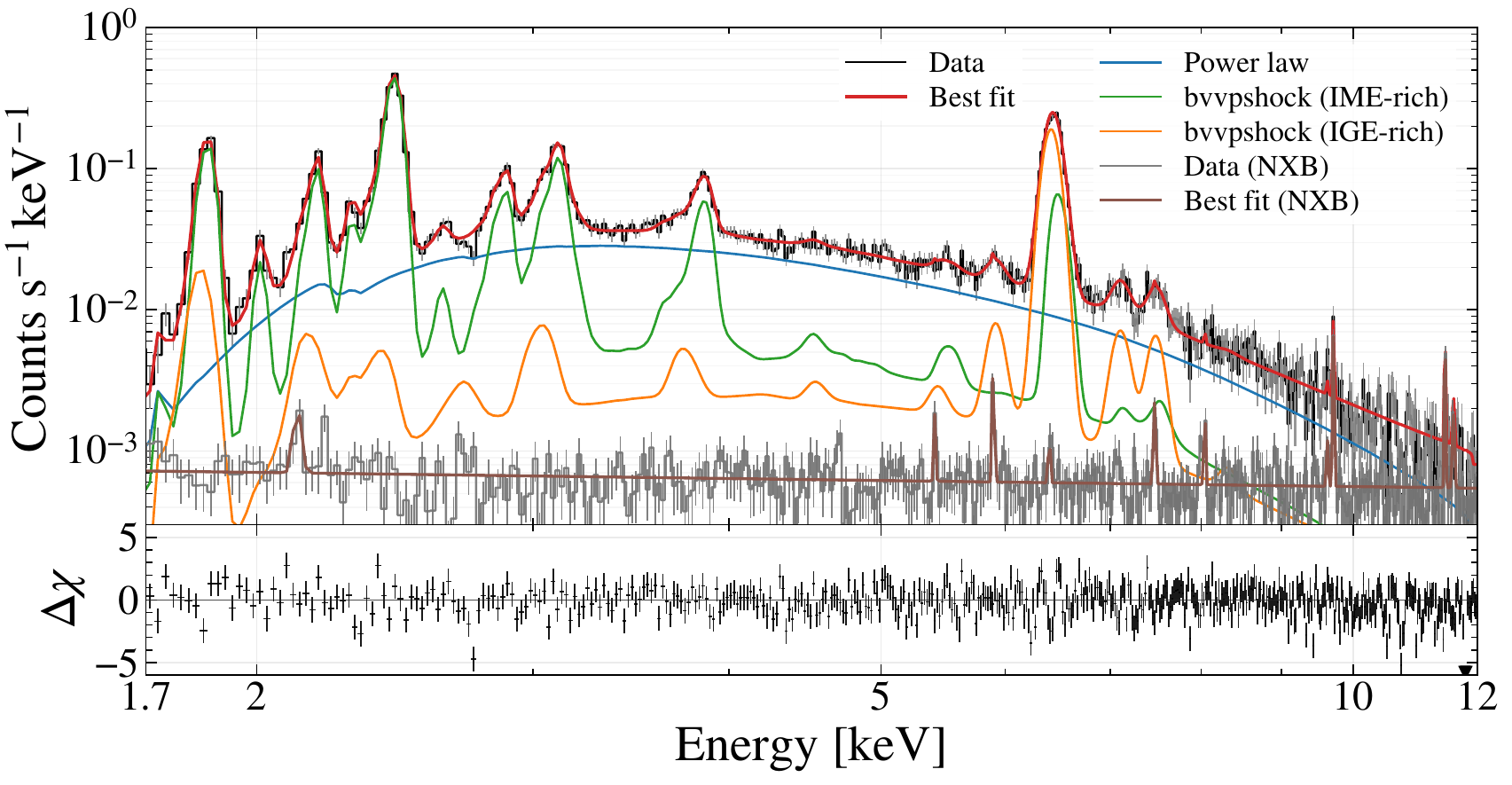}
    \end{minipage}\par
  }
  \caption{Upper left: the same spectra, NXB model, and best-fit Model A as in Figure~\ref{fig:fullarray_spectrum_line_ids}, but with its IGE-rich and IME-rich plasma components and the power-law component shown separately. Upper right: Model B shown in the same way. Lower left and lower right: the corresponding Model A$'$ and Model B$'$ fits shown in the same way. Fit residuals are also shown. The colors denote the total fit including NXB (red), power-law continuum (blue), IME-rich plasma (green), IGE-rich plasma (orange), NXB data (gray), and NXB model (brown).}
  \label{fig:fullarray_spectrum_model_fits}
\end{figure*}

The best-fit model indicates that all of the emission lines are detected at statistically significant levels. The centroid energies and fluxes of the Fe-peak lines are summarized in Table~\ref{tab:line_parameters}. The Resolve Fe K$\alpha$ centroid energy is comparable to earlier measurements (Appendix~\ref{app:fe_ka_flux}). The photon-flux ratios of Cr K$\alpha$, Mn K$\alpha$, Fe K$\beta$, and Ni K$\alpha$ relative to Fe K$\alpha$ are broadly comparable to the literature values, although the Mn K$\alpha$ ratio tends to be higher. The K$\alpha$ centroid energies of Cr, Mn, Fe, and Ni are close to the expected energies for low-ionization ions. Focusing on Fe, the K$\alpha$ and K$\beta$ centroid energies and the K$\beta$-to-K$\alpha$ flux ratio indicate low-ionization Fe, broadly consistent with charge states of \(q\sim14\)--\(17\) \citep{yamaguchi2014a}. %
These IGE lines indicate a low-ionization state, implying an ionization timescale of roughly \(\lesssim 1\times10^{10}\ \mathrm{cm^{-3}\,s}\) for the Fe-peak plasma.

To assess the systematic uncertainty, we evaluated the impact of the instrumental lines in the NXB spectrum.
The instrumental Mn K$\alpha$ lines originate from scattered X-rays from the onboard $^{55}$Fe calibration source used for the calibration pixels.
Given the $^{55}$Fe half-life of 2.74~yr, the Mn K$\alpha$ intensity in the NXB is expected to decrease by $\sim12$\% over the 0.5~yr interval between the first and second observations.
We evaluated the impact of this decay on the source spectrum and found that reducing the NXB Mn K$\alpha$ intensity by 12\% changed the derived Mn K$\alpha$ flux in the source spectrum by less than 1\%; therefore, we neglected this effect in the subsequent analysis.
Even when the NXB Mn K$\alpha$ intensity was scaled by factors of two and one-half, the derived Mn K$\alpha$ flux changed only by about $-7$\% and $+4$\%, respectively, which is smaller than the statistical uncertainty.
A similar trend was found for the instrumental Cr K$\alpha$, Fe K$\alpha$, and Ni K$\alpha$ lines, whose intensities become weaker than that of Mn K$\alpha$ after COR weighting.
This limited impact is also attributable to the fact that the K$\alpha$ lines in the source spectrum are intrinsically broad.
They have a Gaussian width of $\sigma \sim 80$~eV, comparable to that from Chandra observations \citep{kasuga2018}, and about 40 times larger than the effective spectral resolution of Resolve.
Since the instrumental lines are much narrower and weaker than the corresponding features in the source spectrum, their impact on our measurements of line fluxes and the abundances derived in the subsequent analysis is limited.

\begin{table*}[htbp]
  \tiny
  \setlength{\tabcolsep}{3pt}
  \renewcommand{\arraystretch}{0.82}
  \tbl{Best-fit parameters for Models A, B, A$^\prime$, and B$^\prime$}{%
  \begin{tabular}{clcccc}
    \hline
    Component & Parameter & Model A & Model B & Model A$^\prime$ & Model B$^\prime$ \\[-1pt]
    && (nei) & (pshock) & (nei) & (pshock)\\
    \hline
      \multirow{1}{*}{absorption} & $n_{\mathrm{H}}$ ($\times10^{22}\,\mathrm{cm^{-2}}$) & $0.64$ (fixed) & $0.64$ (fixed) & $0.64$ (fixed) & $0.64$ (fixed) \\
    \hline
      \multirow{2}{*}{non-thermal} & $\Gamma$ & $2.97^{+0.07}_{-0.07}$ & $3.00^{+0.06}_{-0.06}$ & $2.99^{+0.07}_{-0.09}$ & $3.01^{+0.07}_{-0.07}$ \\
       & Norm ($\times10^{-2}$) & $1.52^{+0.21}_{-0.22}$ & $1.62^{+0.16}_{-0.14}$ & $1.53^{+0.19}_{-0.29}$ & $1.60^{+0.20}_{-0.18}$ \\
    \hline
      \multirow{13}{*}{\shortstack{IME-rich\\component}} & $kT$ (keV) & $4.4^{+2.0}_{-1.2}$ & $3.4^{+1.3}_{-0.8}$ & $4.5^{+2.1}_{-1.0}$ & $3.6^{+1.1}_{-0.7}$ \\
       & Si ($\times10^{5}$) & $1.00$ (fixed) & $1.00$ (fixed) & $1.00$ (fixed) & $1.00$ (fixed) \\
       & S  ($\times10^{5}$) & $0.86^{+0.08}_{-0.07}$ & $1.00^{+0.09}_{-0.08}$ & $0.83^{+0.06}_{-0.06}$ & $0.93^{+0.10}_{-0.07}$ \\
       & Ar ($\times10^{5}$) & $0.70^{+0.11}_{-0.10}$ & $0.83^{+0.15}_{-0.13}$ & $0.70^{+0.11}_{-0.13}$ & $0.80^{+0.11}_{-0.10}$ \\
       & Ca ($\times10^{5}$) & $1.13^{+0.28}_{-0.22}$ & $1.40^{+0.35}_{-0.30}$ & $1.13^{+0.23}_{-0.22}$ & $1.32^{+0.26}_{-0.23}$ \\
       & Cr ($\times10^{5}$) & $10^{-5}$ (fixed) & $10^{-5}$ (fixed) & $0.85^{+0.94}_{-0.78}$ & $1.20^{+1.26}_{-1.11}$ \\
       & Mn ($\times10^{5}$) & $10^{-5}$ (fixed) & $10^{-5}$ (fixed) & $< 1.72$ & $< 2.37$ \\
       & Fe ($\times10^{5}$) & $10^{-5}$ (fixed) & $10^{-5}$ (fixed) & $0.38^{+0.28}_{-0.21}$ & $< 0.90$ \\
       & Ni ($\times10^{5}$) & $10^{-5}$ (fixed) & $10^{-5}$ (fixed) & $< 1.01$ & $< 1.35$ \\
       & $n_e t$ or $\tau_{\mathrm{u}}$ ($\times10^{10}\,\mathrm{cm^{-3}\,s}$) & $1.69^{+0.19}_{-0.14}$ & $2.8^{+0.5}_{-0.3}$ & $1.62^{+0.16}_{-0.13}$ & $2.6^{+0.4}_{-0.3}$ \\
       & $v_{\rm los}$ ($\mathrm{km\,s^{-1}}$) & $-450^{+160}_{-170}$ & $-480^{+160}_{-170}$ & $-460^{+160}_{-170}$ & $-520^{+170}_{-170}$ \\
       & $\sigma_v$ ($\times10^{3}\,\mathrm{km\,s^{-1}}$) & $2.42^{+0.11}_{-0.11}$ & $2.32^{+0.12}_{-0.12}$ & $2.47^{+0.10}_{-0.10}$ & $2.39^{+0.11}_{-0.11}$ \\
       & Norm ($\times10^{-6}$) & $1.09^{+0.14}_{-0.12}$ & $1.49^{+0.21}_{-0.18}$ & $1.18^{+0.12}_{-0.12}$ & $1.69^{+0.19}_{-0.25}$ \\
    \hline
      \multirow{13}{*}{\shortstack{IGE-rich\\component}} & $kT$ (keV) & $4.3^{+2.8}_{-0.9}$ & $5.6$ (fixed) & $4.3^{+2.4}_{-1.3}$ & $5.6$ (fixed) \\
       & Si ($\times10^{5}$) & $0.44^{+0.39}_{-0.16}$ & $0.39^{+0.12}_{-0.12}$ & $0.44^{+0.35}_{-0.22}$ & $0.42^{+0.18}_{-0.16}$ \\
       & S  ($\times10^{5}$) & $0.14^{+0.12}_{-0.06}$ & $< 0.19$ & $0.13^{+0.10}_{-0.07}$ & $< 0.14$ \\
       & Ar ($\times10^{5}$) & $0.24^{+0.16}_{-0.09}$ & $0.20^{+0.13}_{-0.13}$ & $0.25^{+0.12}_{-0.14}$ & $0.18^{+0.15}_{-0.15}$ \\
       & Ca ($\times10^{5}$) & $0.29^{+0.16}_{-0.10}$ & $0.21^{+0.17}_{-0.17}$ & $0.29^{+0.15}_{-0.12}$ & $< 0.33$ \\
       & Cr ($\times10^{5}$) & $0.67^{+0.43}_{-0.40}$ & $0.83^{+0.46}_{-0.44}$ & $< 0.95$ & $< 1.11$ \\
       & Mn ($\times10^{5}$) & $2.36^{+0.75}_{-0.71}$ & $2.61^{+0.77}_{-0.74}$ & $2.84^{+0.96}_{-1.04}$ & $3.39^{+1.3}_{-1.41}$ \\
       & Fe ($\times10^{5}$) & $1.00$ (fixed) & $1.00$ (fixed) & $1.00$ (fixed) & $1.00$ (fixed) \\
       & Ni ($\times10^{5}$) & $1.33^{+0.30}_{-0.29}$ & $1.19^{+0.26}_{-0.25}$ & $1.36^{+0.56}_{-0.51}$ & $1.38^{+0.46}_{-0.56}$ \\
       & $n_e t$ or $\tau_{\mathrm{u}}$ ($\times10^{9}\,\mathrm{cm^{-3}\,s}$) & $3.4^{+0.7}_{-0.5}$ & $9.5^{+2}_{-2}$ & $3^{+0.6}_{-0.5}$ & $7.1^{+3}_{-2}$ \\
       & $v_{\rm los}$ ($\mathrm{km\,s^{-1}}$) & $-520^{+210}_{-170}$ & $-130^{+340}_{-280}$ & $170^{+340}_{-390}$ & $310^{+540}_{-560}$ \\
       & $\sigma_v$ ($\times10^{3}\,\mathrm{km\,s^{-1}}$) & $3.78^{+0.07}_{-0.07}$ & $3.62^{+0.10}_{-0.12}$ & $3.45^{+0.19}_{-0.16}$ & $3.46^{+0.13}_{-0.21}$ \\
       & Norm ($\times10^{-6}$) & $3.15^{+2.17}_{-1.69}$ & $2.01^{+0.06}_{-0.06}$ & $2.66^{+3.56}_{-1.38}$ & $1.57^{+0.37}_{-0.26}$ \\
    \hline
      \multirow{3}{*}{\shortstack{IGE-rich\\mass ratios}} & Cr/Fe & $0.007^{+0.005}_{-0.005}$ & $0.009^{+0.005}_{-0.005}$ & $<0.011$ & $<0.012$ \\
       & Mn/Fe & $0.019^{+0.006}_{-0.006}$ & $0.021^{+0.006}_{-0.006}$ & $0.023^{+0.008}_{-0.008}$ & $0.027^{+0.010}_{-0.011}$ \\
       & Ni/Fe & $0.058^{+0.013}_{-0.013}$ & $0.052^{+0.011}_{-0.011}$ & $0.059^{+0.025}_{-0.022}$ & $0.060^{+0.020}_{-0.025}$ \\
      \multirow{3}{*}{\shortstack{IGE-rich\\log mass ratios\\(relative to solar)}} & $ \mathrm{[Cr/Fe]}$ & $-0.23^{+0.21}_{-0.40}$ & $-0.14^{+0.19}_{-0.32}$ & $<-0.08$ & $<-0.01$ \\
       & $ \mathrm{[Mn/Fe]}$ & $0.35^{+0.12}_{-0.15}$ & $0.40^{+0.11}_{-0.14}$ & $0.43^{+0.13}_{-0.20}$ & $0.51^{+0.14}_{-0.23}$ \\
       & $ \mathrm{[Ni/Fe]}$ & $0.02^{+0.09}_{-0.11}$ & $-0.03^{+0.09}_{-0.10}$ & $0.03^{+0.15}_{-0.20}$ & $0.04^{+0.13}_{-0.23}$ \\
    \hline
      fit statistic & $C$-stat/d.o.f. & $6726.1/6416$ & $6713.8/6417$ & $6717.4/6412$ & $6710.1/6413$ \\
    \hline
  \end{tabular}
  }
\begin{tabnote}
Abundances for fitting were based on Wilms, Allen, and McCray (\yearcite{wilms2000}), and mass ratios are expressed using the \citet{asplund2009} solar abundances.
\end{tabnote}
\label{tab:param_compare}
\end{table*}

\subsection{Broadband spectrum}

Figure~\ref{fig:fullarray_spectrum_line_ids} shows the spatially integrated 1.7--12 keV Resolve source and NXB spectra. In the 1.7--5 keV band, the spectrum shows a sequence of K-shell features from Si, S, Ar, and Ca, including Si XIII He$\alpha$, Si XIII He$\beta$, Si XIII He$\gamma$, Si XIV Ly$\alpha$, S XV He$\alpha$, S XV He$\beta$, S XVI Ly$\alpha$, Ar XV K$\alpha$, Ar XVII He$\alpha$, and Ca~XVII K$\alpha$, whereas Ti K$\alpha$ emission at $\sim 4.5$~keV is not significantly detected. Some of these complexes also show low-energy shoulders. While the Fe-peak lines indicate low ionization (Section 3.1), the Si--Ca K-shell lines indicate the presence of a more highly ionized plasma component. Although the He$\alpha$ complexes are not fully resolved, the measured Gaussian width is \(\sigma\sim20\)~eV for Si XIII He$\alpha$, significantly narrower than those of the Fe-peak K-shell lines.

To quantify the broadband spectral characteristics, we modeled the spectrum with a combination of thermal and non-thermal components. Motivated by the low-ionization state inferred above from the Fe-peak lines, we introduced one IGE-rich plasma component. We then added a second plasma component that is rich in IMEs from Si to Ca, in order to account for the more highly ionized Si--Ca emission relative to the IGE-rich component. The non-thermal X-ray emission studied in previous observations (e.g., \cite{bamba2005,sapienza2024}) was represented by a power-law component. To take into account both line-of-sight velocity dispersion and thermal broadening, we adopted velocity-broadened NEI models in XSPEC. Specifically, Model A represents the IGE-rich and IME-rich plasmas with single-ionization-timescale NEI components (\texttt{bvvnei}), whereas Model B uses plane-parallel shock NEI components (\texttt{bvvpshock}), which include a post-shock ionization-timescale distribution often used empirically for young SNR plasmas. In the \texttt{bvvpshock} components, the lower ionization timescale was fixed at zero and the upper ionization timescale \(\tau_{\mathrm{u}}\) was allowed to vary. For simplicity, we refer to \(n_{\rm e}t\) in Model A and \(\tau_{\mathrm{u}}\) in Model B collectively as \(\tau\) below. Models A$^\prime$ and B$^\prime$ are based on Models A and B, respectively, with the Cr, Mn, Fe, and Ni abundances of the IME-rich component as additional free parameters. These fits test the robustness of the IGE-rich mass ratios (Section~\ref{sec:ige_mass_ratios}).
To represent the pure-metal ejecta, the Si and Fe abundances were fixed at $10^{5}$ times solar in the IME-rich and IGE-rich components, respectively.
The interstellar absorption column density, $N_{\rm H}$, was fixed at $6.4\times10^{21}\ {\rm cm^{-2}}$ \citep{katsuda2015}.
In Models B and B$^\prime$, the IGE electron temperature had 90\% lower limits of 4.7 and 3.9~keV, respectively, but no upper bound was obtained up to 10~keV.
These weak temperature constraints may be due to the absence of the Fe L band, which is outside the energy range of Resolve with the gate valve closed.
We fixed it at 5.6~keV as a representative value comparable to previous X-ray temperature estimates (e.g., \cite{park2013,holland-ashford2023}).
When the IGE temperature was varied from its 90\% lower limit to 10~keV in each model, the best-fit IGE Cr/Fe, Mn/Fe, and Ni/Fe ratios remained within the ranges listed in Table~\ref{tab:param_compare}.

Figure~\ref{fig:fullarray_spectrum_model_fits} shows the 1.7--12 keV spectra with the best-fit components for these four models. The parameters are summarized in Table~\ref{tab:param_compare}. Models A and B reproduce the broadband spectrum with comparable fit statistics, yielding $C$-stat/d.o.f. = 6726.1/6416 and 6713.8/6417, respectively.
The Si--Ca K-shell features associated with relatively high ionization are mainly reproduced by the IME-rich component, whereas their low-energy shoulders can be explained by a minor contribution from lower-ionization line emission.

The photon index and flux of the non-thermal component are consistent with previous hard-band measurements with Suzaku/HXD and NuSTAR/FPM \citep{nagayoshi2021,sapienza2022}.
The ionization timescale of the IME-rich component is larger than that of the IGE-rich component by a factor of a few, indicating a higher ionization state for the IME-rich plasma. This trend is consistent with the broad ejecta stratification inferred from previous spatial analyses, in which IME-rich material lies outside the IGE-rich ejecta \citep{cassam-chenai2004}.

The best-fit IME temperatures are higher than the approximately 2~keV reported in \citet{katsuda2015} and \citet{holland-ashford2023}.
In these broader-band analyses, IME-rich components at two temperatures were fitted with CSM emission, using both the Si and S K-shell complexes and the Fe L band with high photon statistics, whereas we mainly use the Si and S complexes.
If we fixed the IME temperature at 2~keV, the best-fit Cr/Fe, Mn/Fe, and Ni/Fe mass ratios of the IGE-rich plasma remained within the 90\% confidence intervals in Table~\ref{tab:param_compare} for all four models, although the $C$-stat increased by up to $\sim20$.
In our spatially integrated analysis, which focuses on the IGE abundance ratios, we did not add CSM or low-temperature components that were not statistically required.

\subsubsection{Line widths and line shifts}

The best-fit velocity-broadening parameters characterize the observed line-profile widths of the two ejecta components. In Model A, the IME-rich and IGE-rich components have \(\sigma_v\simeq2400\pm100\) and \(3800\pm100\ {\rm km\,s^{-1}}\), respectively. The IGE-rich width is large compared with Resolve line-width measurements of Fe K-shell complexes in other SNRs observed during the PV phase (Appendix~\ref{app:line_widths}). Because several effects can contribute to the observed widths, these fitted \(\sigma_v\) values should be regarded as phenomenological upper limits on any broadening not already included in the line complexes of the NEI models, rather than as physical velocity dispersions.

The inferred line shifts indicate that the IME-rich component has a modest line-of-sight blueshift in both models, with \(v_{\rm los}\sim-500\ {\rm km\,s^{-1}}\). This shift is less sensitive to the fitted \(\tau\), because the prominent He-like and H-like line energies depend only weakly on \(\tau\) under these plasma conditions. By contrast, the IGE-rich line shift is more sensitive to \(\tau\); Model A gives a comparable blueshift, whereas Model B is consistent with zero because the Fe~K centroid is coupled to the allowed \(\tau\) distribution.

\subsubsection{IGE mass ratios}
\label{sec:ige_mass_ratios}

To compare the broadband-fit results with explosion scenarios, we use IGE mass ratios relative to Fe.
We calculate these ratios from the abundances of the low-ionization IGE-rich component as
\begin{equation}
  \frac{M_X}{M_{\rm Fe}}
  = \frac{a_X}{a_{\rm Fe}}
    \left(\frac{n_X}{n_{\rm Fe}}\right)_{\odot}
    \frac{m_X}{m_{\rm Fe}},
\end{equation}
where $a_X$, $n_X$, and $m_X$ are the abundance parameter in solar units, number density, and atomic mass of element $X$, respectively.
We define the logarithmic mass ratios relative to solar as \mbox{$[X/\mathrm{Fe}] = \log_{10}[(M_X/M_{\rm Fe})/(M_X/M_{\rm Fe})_{\odot}]$}, using the solar abundances of \citet{asplund2009}.

These ratios refer to the plasma that mainly emits the Fe K blends in the Resolve spectrum.
Previous X-ray imaging and spectroscopy associated Fe L emission with shocked ejecta and showed that Fe K and Fe L emission are spatially distinct in Kepler's SNR \citep{reynolds2007,cassam-chenai2004}.
In the soft X-ray plasma mapped by Sun and Chen (\yearcite{sun2019a}), \(kT_{\rm e}\) extends from \(\sim0.3\)~keV to at least \(\sim1.5\)~keV, with a mean \(kT_{\rm e}\) of \(0.52^{+0.16}_{-0.13}\)~keV when weighted by emission measure.
The Fe-L complex is dominated by L-shell transitions from Fe ions with \(q\sim16\)--\(23\) \citep{gu2019}.
By contrast, Fe K-shell emission is inefficient in plasma with \(kT_{\rm e}\lesssim1\)~keV, because K-shell transitions in Fe require excitation by higher-energy electrons \citep{yamaguchi2014a}.
The observed Fe K$\alpha$ and K$\beta$ features indicate \(q\sim14\)--\(17\) \citep{yamaguchi2014a}, suggesting differences in the dominant ionization states traced by the Fe K and Fe L emission.
These spatial and spectral differences are consistent with a broadly stratified ejecta structure, in which Fe K emission tends to trace less ionized inner ejecta with higher electron temperatures, and Fe L emission tends to trace more highly ionized outer ejecta with lower electron temperatures \citep{cassam-chenai2004,katsuda2015}.
Therefore, the measured IGE-rich mass ratios should be interpreted as those of the low-ionization IGE-rich plasma within the Resolve FoV, not as mass ratios of the entire iron ejecta in Kepler's SNR.
The spatially integrated Fe K emission may be dominated by a localized portion of the ejecta or may include contributions from multiple such portions.

The resulting ratios show a characteristic pattern, with Mn/Fe exceeding the solar ratio, Cr/Fe being consistent with or below solar, and Ni/Fe being consistent with solar.
For Model A, we obtained \([\mathrm{Mn}/\mathrm{Fe}] = 0.35^{+0.12}_{-0.15}\), \([\mathrm{Cr}/\mathrm{Fe}] = -0.23^{+0.21}_{-0.40}\), and \([\mathrm{Ni}/\mathrm{Fe}] = 0.02^{+0.09}_{-0.11}\).
Although Model B adopts a different ionization-timescale distribution, it gives consistent ratios, indicating that the inferred IGE mass ratios are robust to the ionization-timescale treatment under these plasma conditions.
Allowing the Ti abundance in the IGE-rich component to vary gives 90\% upper limits on the Ti/Fe mass ratio of 1.2 and 1.6 times solar for Models A and B, respectively.

For the fits in which Cr, Mn, Fe, and Ni in the IME-rich component are also allowed to vary, Model A$^\prime$ gives for the IGE-rich component \([\mathrm{Cr}/\mathrm{Fe}] < -0.08\), \([\mathrm{Mn}/\mathrm{Fe}] = 0.43^{+0.13}_{-0.20}\), and \([\mathrm{Ni}/\mathrm{Fe}] = 0.03^{+0.15}_{-0.20}\), while Model B$^\prime$ gives \([\mathrm{Cr}/\mathrm{Fe}] < -0.01\), \([\mathrm{Mn}/\mathrm{Fe}] = 0.51^{+0.14}_{-0.23}\), and \([\mathrm{Ni}/\mathrm{Fe}] = 0.04^{+0.13}_{-0.23}\).
Part of the Cr K$\alpha$ flux can then be attributed to the IME-rich component, and the IGE-rich Cr abundance is consistent with zero in both models.
By contrast, little of the Mn K$\alpha$ flux is attributed to the IME-rich component because the observed low-ionization Mn K$\alpha$ feature does not match the centroid energy expected from the relatively high-\(\tau\) IME-rich plasma.
Ni K$\alpha$ can also receive some contribution from the IME-rich component, increasing its uncertainty, but the inferred IGE-rich Ni/Fe ratio is nearly unchanged.
The IME-rich component can contribute to the high-energy side of the Fe K$\alpha$ blend, but accounts for only about 20\% of the total Fe K$\alpha$-band flux in both models.
The IME-rich mass ratios are only weakly constrained, with the Mn and Ni abundances consistent with zero in both Models A$^\prime$ and B$^\prime$ and the Fe abundance consistent with zero in Model B$^\prime$ (Table~\ref{tab:param_compare}).
Overall, allowing for iron-group K-shell emission from the IME-rich component does not change the qualitative pattern of the inferred IGE-rich mass ratios, even at temperatures higher than those inferred in previous studies.
Given this robustness, we use Model A as a simple reference model for the interpretation below. It also gives the lowest best-fit Mn/Fe ratio among the four models, providing a conservative basis for discussing the Mn enhancement.

\FloatBarrier

\section{Discussion}

In this study, we characterized the spatially integrated 1.7--12~keV Resolve spectrum with a model consisting of a non-thermal continuum, an IME-rich NEI component, and a low-ionization IGE-rich NEI component.
The comparisons below use the IGE mass ratios of the low-ionization IGE-rich plasma within the Resolve FoV that mainly emits the Fe K blends, not those of the entire iron ejecta in Kepler's SNR.
The spatially integrated Fe K emission may be dominated by a localized portion of the ejecta or may include contributions from multiple such portions.
The derived mass ratios show supersolar Mn/Fe, Cr/Fe consistent with or below solar, and Ni/Fe consistent with solar.

\begin{figure*}[!t]
  \begin{center}
    \includegraphics[width=0.98\textwidth,angle=0]{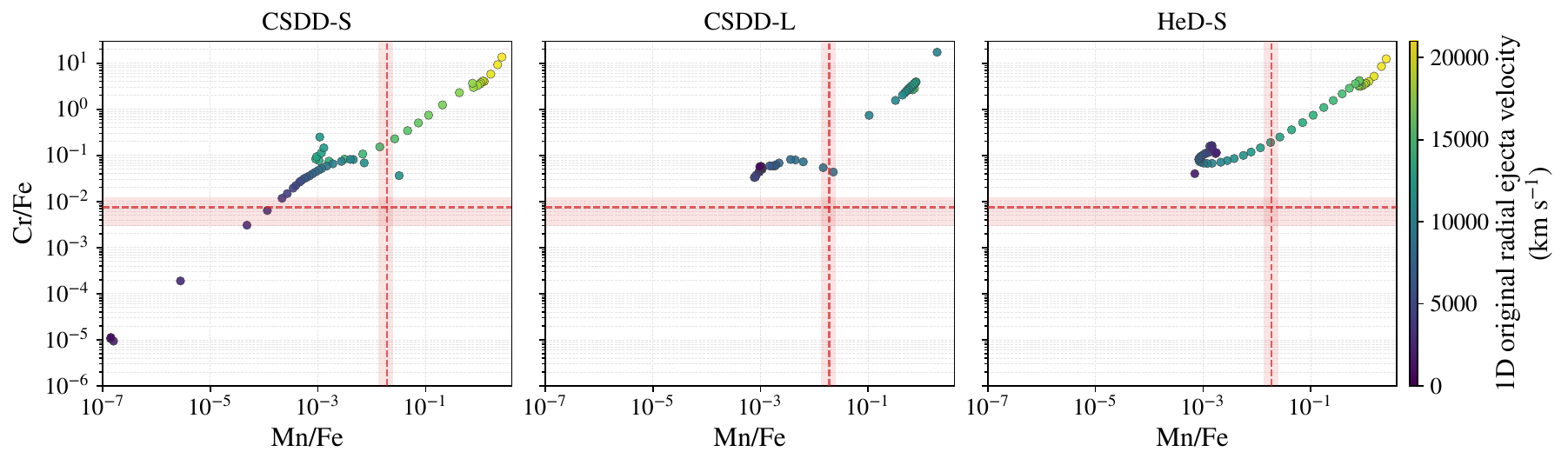}
  \end{center}
  \caption{Mn/Fe and Cr/Fe mass ratios of the ejecta, color-coded according to their original radial velocity, in the spherically averaged one-dimensional isotope profiles for the three He-shell detonation cases considered here: core--shell double detonations of low-mass CO cores with a prominent He shell (CSDD-S and CSDD-L, with CO-core masses of $0.58$ and $0.45\,M_\odot$, respectively) and a He-shell detonation without CO-core detonation (HeD-S). Each point represents the ejecta at a given radial velocity in these profiles, with mass ratios evaluated after 420~yr of radioactive decay. The red bands and dashed lines show the measured 90\% confidence intervals and best-fit mass ratios. The CSDD-S and CSDD-L models are from \citet{sim2012}, and the HeD-S model is from \citet{lach2020}.}
  \label{fig:sub_mch_comparison}
\end{figure*}

Mn and Cr are synthesized through different channels and have different sensitivities to the electron fraction $Y_{\rm e}$ at freeze-out.
Stable $^{55}\mathrm{Mn}$ is produced predominantly via radioactive $^{55}\mathrm{Co}$, whose yield is enhanced under neutron-rich conditions.
By contrast, stable Cr can receive contributions from more than one isotope channel.
One important channel is the $^{52}\mathrm{Cr}$ contribution: incomplete Si burning mainly produces radioactive $^{52}\mathrm{Fe}$, which decays through $^{52}\mathrm{Mn}$ to stable $^{52}\mathrm{Cr}$.
The $^{52}\mathrm{Fe}$ yield is less sensitive to modest decreases in $Y_{\rm e}$ than the $^{55}\mathrm{Co}$ yield, so higher progenitor metallicity tends to increase Mn/Fe while leaving this Cr contribution nearly unchanged \citep{park2013}.
In addition to the effect of progenitor metallicity, high-density burning, as expected in near-$\mathrm{M}_{\rm Ch}$ explosions, can further reduce $Y_{\rm e}$ through electron captures and enhance the production of neutron-rich species.
Another possible contribution comes from more neutronized Cr isotopes in lower-$Y_{\rm e}$ material.
In the high-density deflagration-to-detonation transition (DDT) models of Leung and Nomoto (\yearcite{leung2018}), the relevant Cr isotope is mainly $^{54}\mathrm{Cr}$; the same strongly neutronized regime can also enhance other low-$Y_{\rm e}$ isotopes such as $^{50}\mathrm{Ti}$ \citep{ohshiro2021a}.

X-ray spectra constrain the total Cr abundance, not the isotopic composition, and therefore cannot separate $^{52}\mathrm{Cr}$ from $^{54}\mathrm{Cr}$.
The observed Cr/Fe ratio therefore constrains two possibilities below: an excess of $^{52}\mathrm{Cr}$ from He-shell or incomplete-Si-burning ejecta in the sub-$\mathrm{M}_{\rm Ch}$ comparison (Section~\ref{subsec:discussion_sub_mch}), and a dominant contribution from strongly neutronized $^{54}\mathrm{Cr}$-rich ejecta in the near-$\mathrm{M}_{\rm Ch}$ comparison (Section~\ref{subsec:discussion_near_mch}), both of which would raise the total Cr/Fe ratio.
Comparisons with theoretical models therefore constrain both progenitor conditions and burning regimes.
We first examine sub-$\mathrm{M}_{\rm Ch}$ scenarios reported to produce supersolar Mn/Fe, and then turn to near-$\mathrm{M}_{\rm Ch}$ scenarios.
\subsection{Sub-$\mathrm{M}_{\rm Ch}$ scenarios}
\label{subsec:discussion_sub_mch}

Sub-$\mathrm{M}_{\rm Ch}$ SN~Ia explosions can arise in the SD channel as well as the double-degenerate channel \citep{ruiter2025}.
\citet{lach2020} reported that He-shell detonations in some sub-$\mathrm{M}_{\rm Ch}$ explosions can produce supersolar Mn/Fe ratios.
To compare our measured mass ratios with such supersolar Mn/Fe cases, we use the core--shell double-detonation models CSDD-S and CSDD-L, which follow low-mass CO cores of $0.58$ and $0.45\,M_\odot$, respectively, with a prominent He shell and a secondary CO-core detonation triggered by the He-shell detonation \citep{sim2012}.
As a limiting case, we also include the HeD-S model, which has the same initial system as CSDD-S but no CO-core detonation \citep{lach2020}.

Figure~\ref{fig:sub_mch_comparison} compares our measured Mn/Fe and Cr/Fe mass ratios with mass ratios of the ejecta in these three cases, color-coded as a function of their original radial velocity.
Using the spherically averaged 1D isotope profiles from the Heidelberg Supernova Model Archive, as described by Kromer, Ohlmann, and R{\"o}pke (\yearcite{kromer2017}), we computed Cr/Fe and Mn/Fe mass ratios from the isotope abundances after radioactive decay.
In all three cases, the Mn/Fe mass ratios of the ejecta at some radial velocities can reach or exceed the measured value, but the ejecta at those velocities also have Cr/Fe above the measured range.
Thus, neither ejecta at a given radial velocity nor mixtures of ejecta at different radial velocities naturally reproduce the measured combination of high Mn/Fe and low Cr/Fe.
In addition, the lower-velocity ejecta, which would more naturally correspond to later-shocked low-ionization IGE-rich ejecta, have too low Mn/Fe compared with the measured value.
\citet{gronow2021} explored double-detonation models over CO-core masses of $0.8$--$1.1\,M_\odot$, He-shell masses of $0.02$--$0.1\,M_\odot$, and metallicities of $0.01$--$3\,Z_\odot$.
The integrated ejecta yields of some $3\,Z_\odot$ cases reach the measured Mn/Fe range, but also have relatively high Cr/Fe.
As a result, some of the published He-shell detonation and double-detonation models that predict Cr/Fe comparable to or higher than Mn/Fe are not fully consistent with our measured mass ratios.

Another sub-$\mathrm{M}_{\rm Ch}$ scenario is represented by pure CO detonation models without a He shell \citep{bravo2019,holland-ashford2023}.
Their $Z=3.5\,Z_\odot$ cases can reach the measured Mn/Fe range.
However, the similar spatial distributions of Mn and IMEs in these models suggest comparable shock-heating histories, making the observed low-ionization Mn emission difficult to explain.
If the Mn-emitting ejecta had the same \(\tau\) as the IME-rich plasma, the Mn K$\alpha$ centroid would be approximately 100~eV higher than observed.

\subsection{Near-$\mathrm{M}_{\mathrm{Ch}}$ scenarios}
\label{subsec:discussion_near_mch}
Near-$\mathrm{M}_{\rm Ch}$ SN~Ia progenitors can be realized in both the SD channel and the CD channel.
We compare the observed mass ratios with the six near-$\mathrm{M}_{\rm Ch}$ delayed-detonation calculations from Leung and Nomoto (\yearcite{leung2018}), computed for central densities $\rho_{\rm c}=1\times10^{9}$, $3\times10^{9}$, and $5\times10^{9}\ {\rm g\ cm^{-3}}$ and metallicities $Z=1Z_\odot$ and $3\,Z_\odot$.
These central densities lie below, at, and above that adopted in the reference model for a typical SN Ia, respectively.
These DDT calculations provide nucleosynthetic yields applicable to either progenitor channel.

\begin{figure*}[p]
  {\centering
    \includegraphics[width=0.73\linewidth,angle=0]{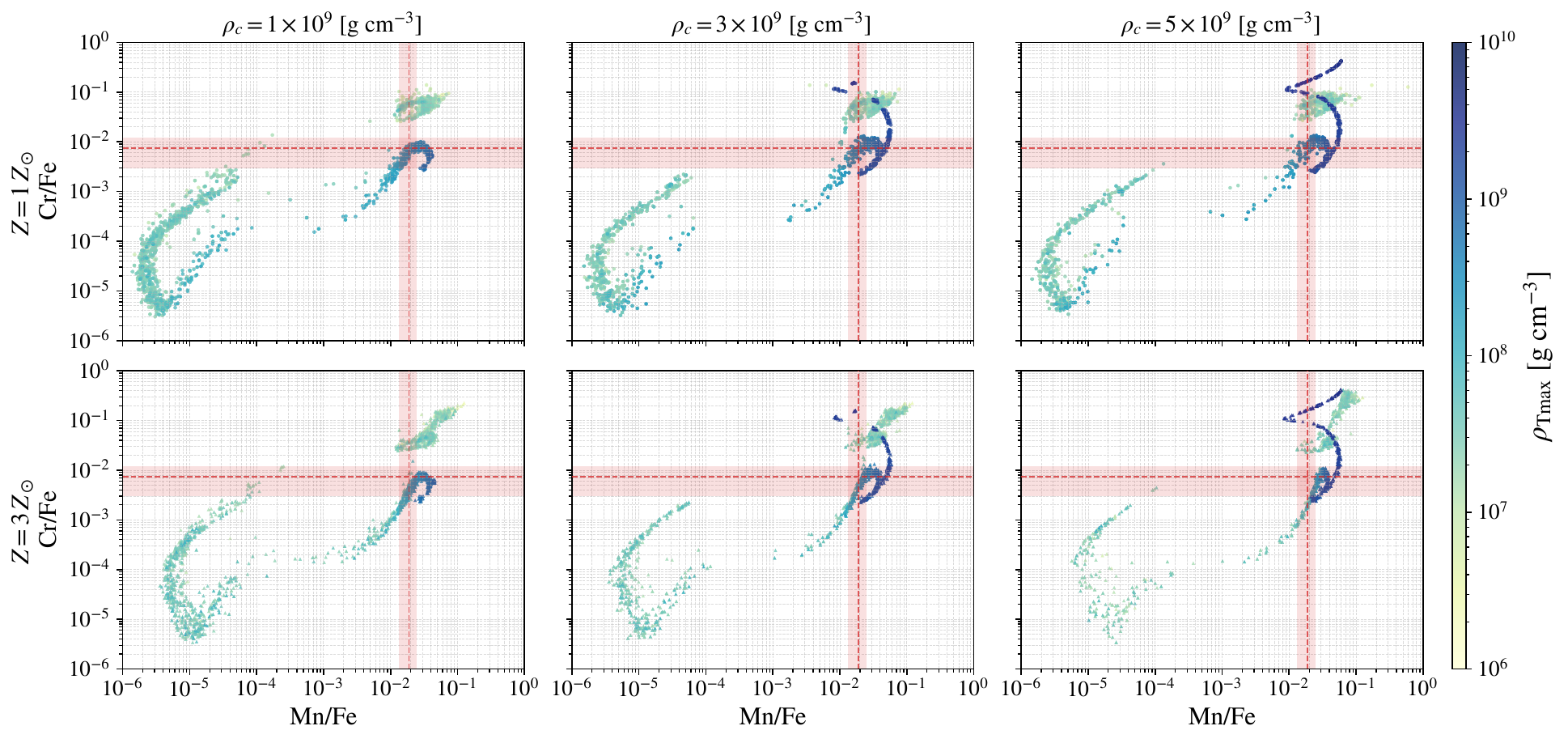}\\
    \includegraphics[width=0.73\linewidth,angle=0]{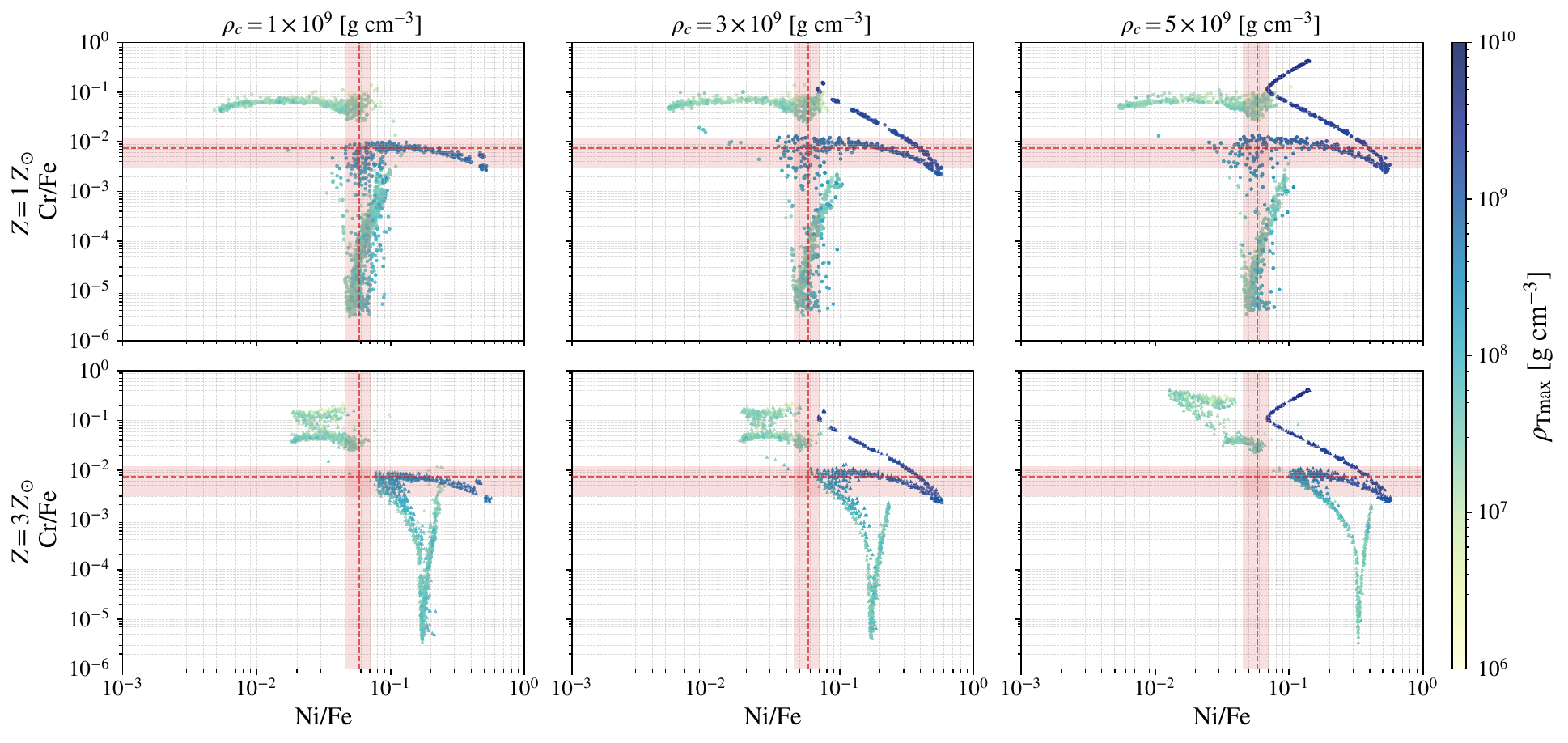}
    \par}
  \caption{Comparison of the observed mass ratios of Kepler's SNR with tracer-particle yields from the deflagration-to-detonation transition (DDT) models of Leung and Nomoto (\yearcite{leung2018}). The upper panels show Cr/Fe versus Mn/Fe, and the lower panels show Cr/Fe versus Ni/Fe. Point colors show $\rho_{\rm Tmax}$, the density when each tracer particle reaches its maximum temperature. Red bands indicate the observed ranges. Rows correspond to $Z=1Z_\odot$ and $3Z_\odot$, and columns correspond to $\rho_{\rm c}=1\times10^{9}$, $3\times10^{9}$, and $5\times10^{9}\,\mathrm{g\,cm^{-3}}$.}
  \label{fig:Leung2018_comparison}

  \vspace{1mm}
  {\centering
    \includegraphics[width=0.73\linewidth,angle=0]{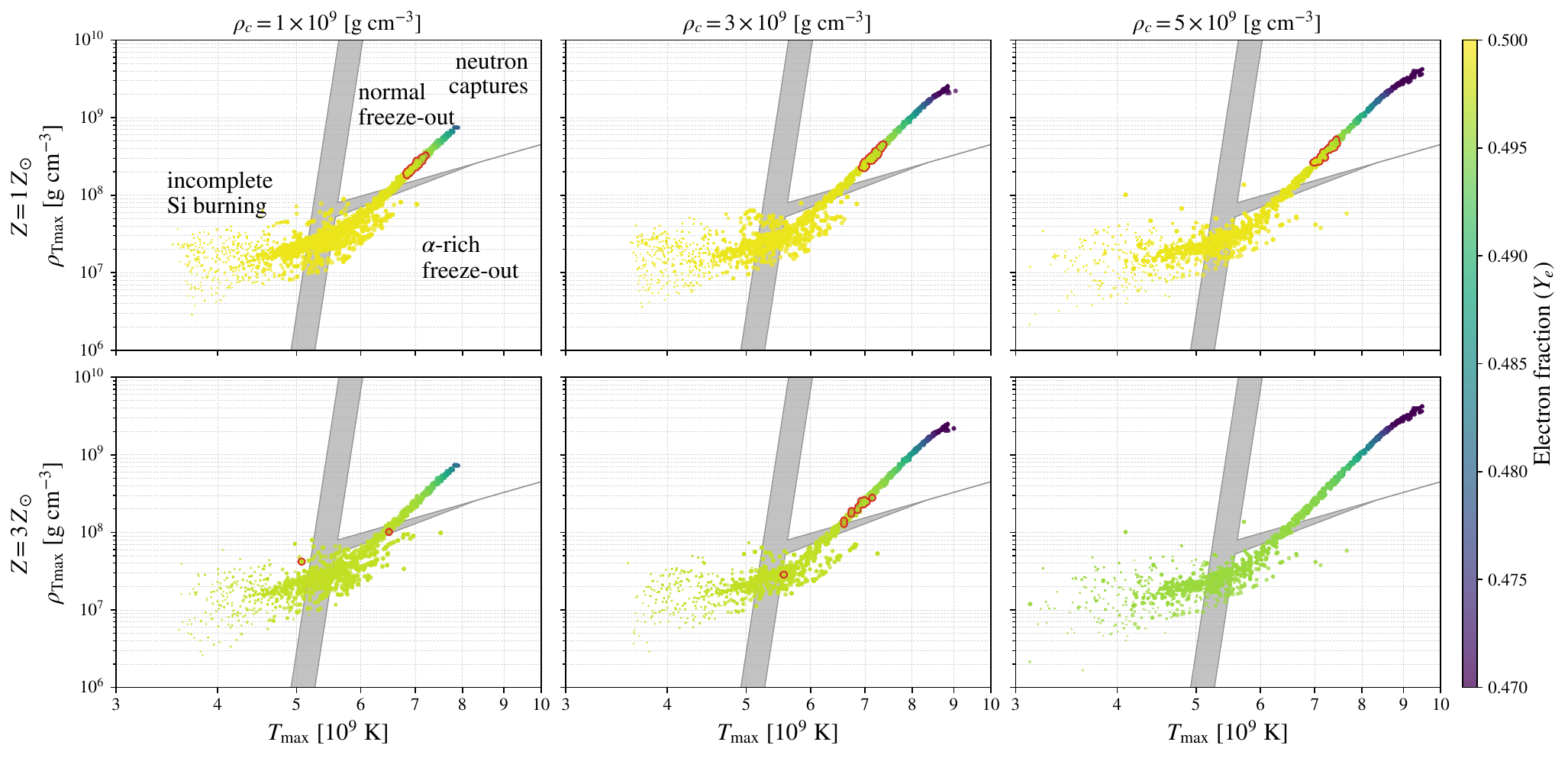}
    \par}
  \caption{Distribution of tracer particles from the DDT models of Leung and Nomoto (\yearcite{leung2018}) in the $T_{\rm max}$--$\rho_{\rm Tmax}$ plane. Point colors show $Y_e$, point sizes increase with the final stable Fe fraction, and red circles mark tracer particles within the observed Cr/Fe, Mn/Fe, and Ni/Fe ranges. Gray regions and lines show the burning-regime guide from \citet{lach2020}. The row and column layout is the same as in Figure~\ref{fig:Leung2018_comparison}.}
  \label{fig:Leung2018_trho}
\end{figure*}

\begin{figure*}
  \begin{center}
    \includegraphics[width=0.80\linewidth]{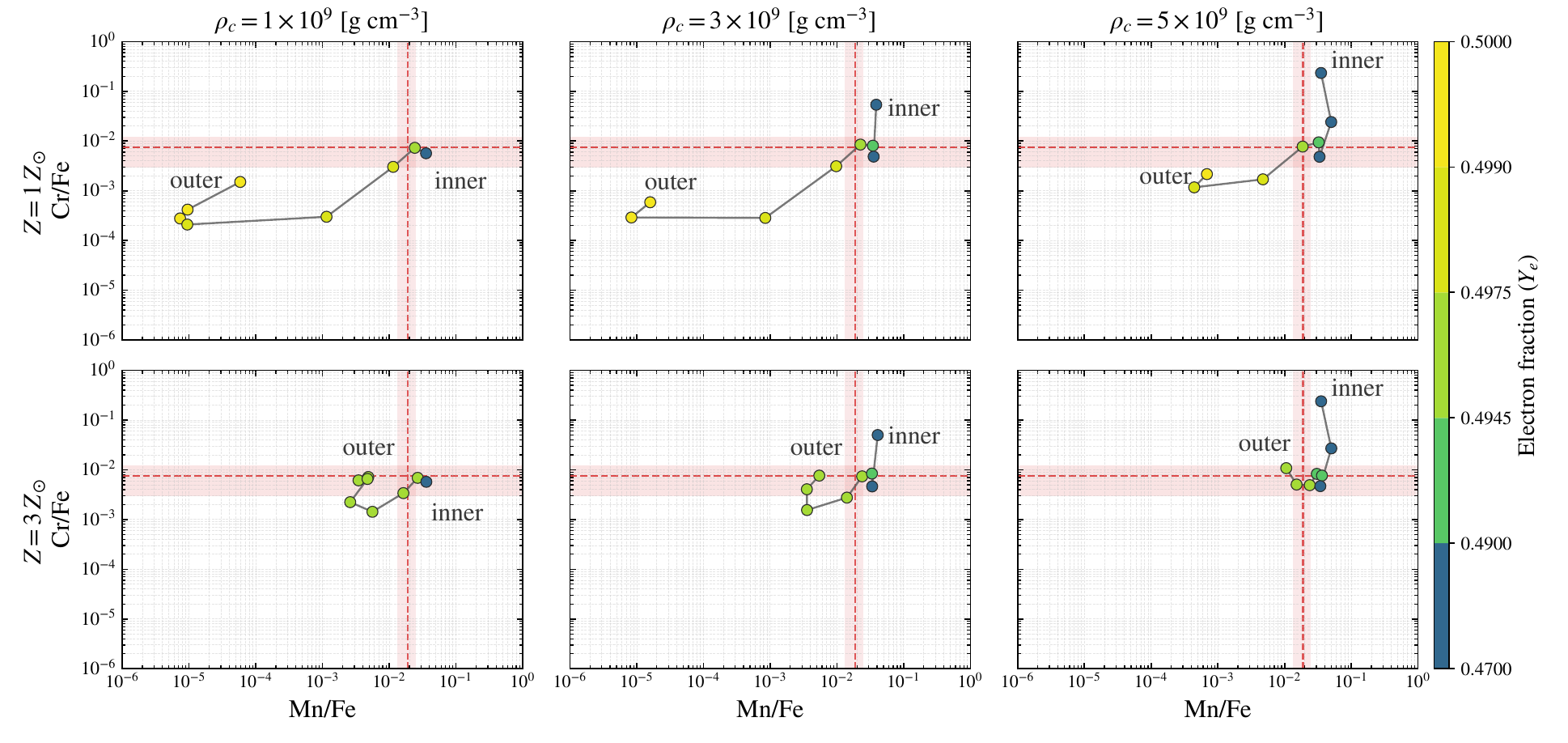}\\[-2mm]
    \includegraphics[width=0.80\linewidth]{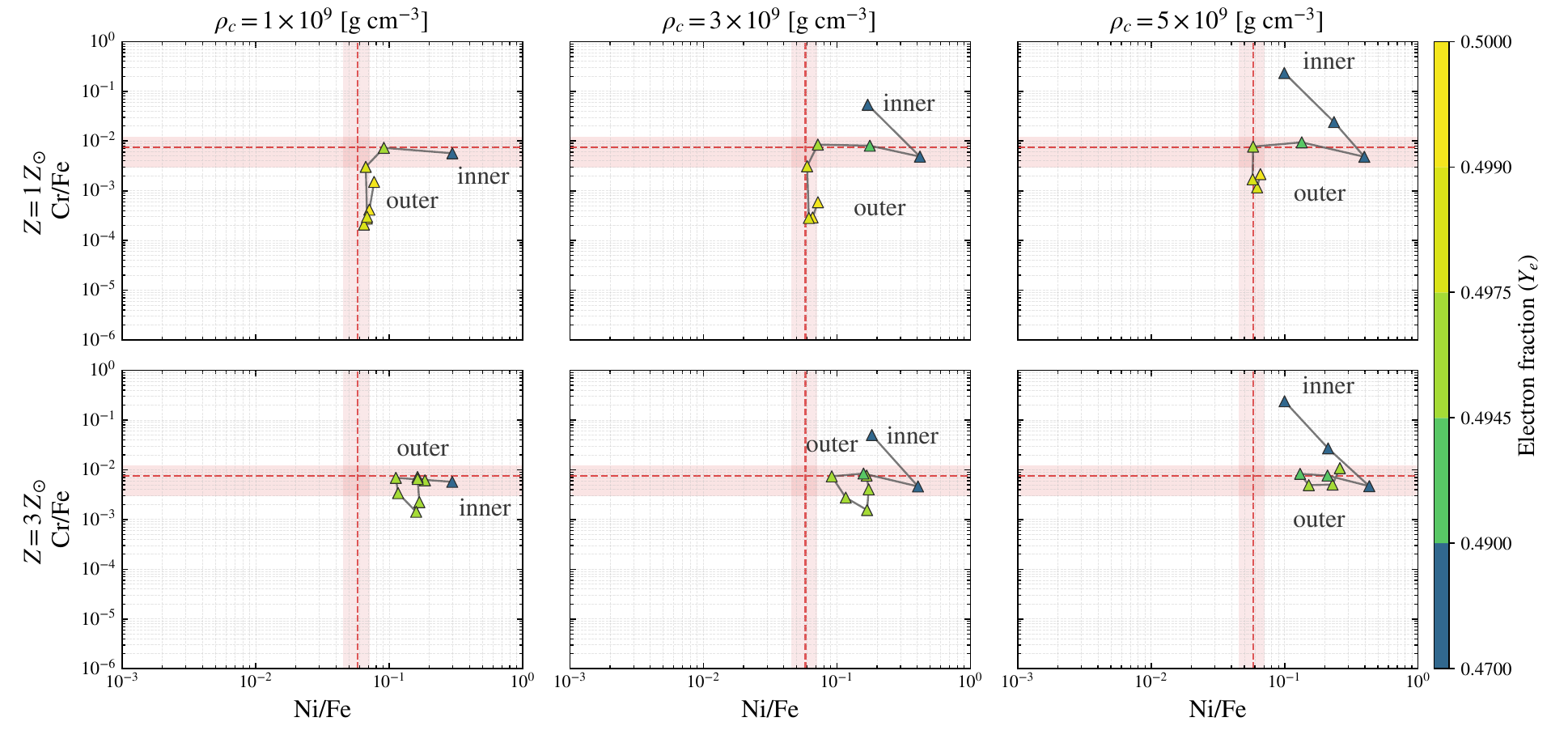}
  \end{center}
  \caption{Mass ratios from the stable nucleosynthetic yields of ejecta in the $\alpha$-rich freeze-out, normal freeze-out, and neutron-rich NSE regions (Figure~\ref{fig:Leung2018_trho}) within each DDT model of Leung and Nomoto (\yearcite{leung2018}), grouped into eight outer-to-inner subsets with approximately equal ejecta mass after arranging them by increasing $\rho_{\rm Tmax}$. Point colors indicate the median $Y_e$ of each group using the same color scale as Figure~\ref{fig:Leung2018_trho}. Red bands indicate the observed ranges. In each panel, IME-rich ejecta are excluded. The upper panels show Cr/Fe versus Mn/Fe, and the lower panels show Cr/Fe versus Ni/Fe. The row and column layout is the same as in Figure~\ref{fig:Leung2018_comparison}.}
  \label{fig:Leung2018_stable_fe_fraction_2x3}
\end{figure*}

Figure~\ref{fig:Leung2018_comparison} compares the observed Cr/Fe, Mn/Fe, and Ni/Fe mass ratios with local mass ratios from the stable nucleosynthetic yields for the six $\rho_{\rm c}$--$Z$ parameter sets.
The points are color-coded by $\rho_{\rm Tmax}$, the density when each tracer particle reaches its maximum temperature.
In most of the parameter sets, some local yield ratios are consistent with the observed ranges, although the corresponding ejecta account for less than 10\% of the total ejecta mass in each parameter set.
Lower-density ejecta with $\rho_{\rm Tmax}\sim 10^{8}\ {\rm g\ cm^{-3}}$ do not readily reproduce the observed combination of supersolar Mn/Fe and modest Cr/Fe, even when combined.
They tend either to have Cr/Fe above the observed range or to fall below both the observed Cr/Fe and Mn/Fe ranges.

To identify the burning conditions relevant to the observed mass ratios, Figure~\ref{fig:Leung2018_trho} shows the tracer particles from Figure~\ref{fig:Leung2018_comparison} in the $T_{\rm max}$--$\rho_{\rm Tmax}$ plane.
The NSE boundary separates incomplete Si burning from NSE burning.
Within the NSE regime, density and entropy mainly separate $\alpha$-rich from normal freeze-out, and the most neutronized ejecta are labeled neutron-rich NSE \citep{woosley1973,lach2020}.
The tracer particles with yield ratios consistent with the observed ranges are concentrated at $\rho_{\rm Tmax}$ of a few $\times 10^{8}\ {\rm g\ cm^{-3}}$ and have representative $Y_e\simeq0.497$.
They correspond mainly to normal freeze-out from NSE.
The lower-density regions contain relatively larger contributions from incomplete Si burning and $\alpha$-rich freeze-out.
Although most of these lower-density ejecta do not individually reproduce the measured ratios, $\alpha$-rich freeze-out efficiently produces $^{56}$Fe and can still affect the mass ratios of combined ejecta examined in Figure~\ref{fig:Leung2018_stable_fe_fraction_2x3}.

Figure~\ref{fig:Leung2018_stable_fe_fraction_2x3} compares the observed Cr/Fe, Mn/Fe, and Ni/Fe mass-ratio ranges with mass ratios calculated by integrating the stable nucleosynthetic yields.
For each $\rho_{\rm c}$--$Z$ parameter set, ejecta from the $\alpha$-rich freeze-out, normal freeze-out, and neutron-rich NSE regions are arranged from outer to inner ejecta layers and grouped into eight subsets with approximately equal ejecta mass.
A moderate increase in $Z$ ($Z\gtrsim 1 Z_{\odot}$) tends to raise Mn/Fe in the outer groups toward the observed range, with a smaller relative increase in Ni/Fe.
In the low-$\rho_{\rm c}$ models with $\rho_{\rm c}=1\times10^{9}\ {\rm g\ cm^{-3}}$ and $Z=1$--$3\,Z_{\odot}$, the ejecta in the inner groups can approach the observed mass ratios if they are shock heated and dominate the observed IGE-rich component.
This interpretation is demanding for Kepler's SNR because it would require the reverse shock to have reached the inner Fe-rich ejecta by the $\sim420$ yr age at the time of observation.
It would also require the IGE-rich component to be dominated by the ejecta in those inner groups, whereas most of the ejecta in the low-$\rho_{\rm c}$ models remains close to $Y_e\simeq0.5$, where Mn is produced inefficiently.
Thus, the low-$\rho_{\rm c}$ cases can approach the observed ratios only if the ejecta in those inner groups dominate the observed IGE-rich component.
By contrast, in some models with $\rho_{\rm c}\sim 3$--$5\times 10^{9}\ {\rm g\ cm^{-3}}$ and $Z\sim 1Z_{\odot}$, the observed Mn/Fe, Cr/Fe, and Ni/Fe ratios can be broadly reproduced by individual Fe-rich ejecta groups or combinations of such groups in Figure~\ref{fig:Leung2018_stable_fe_fraction_2x3}, without requiring the most neutronized innermost ejecta to dominate the observed emission.
In the DDT models shown here, once the burning proceeds at sufficiently high density ($\gtrsim$ a few $\times 10^{8}\ {\rm g\ cm^{-3}}$) electron captures reduce the electron fraction $Y_e$, promoting the synthesis of low-$Y_e$ isotopes.
Consequently, neutron-rich stable nuclei such as $^{54}$Cr, $^{55}$Mn, and $^{58}$Ni become relatively enhanced in the innermost ejecta that burned at the highest densities.
This indicates that, in addition to the supersolar-metallicity interpretation previously discussed for Kepler's SNR \citep{park2013}, a near-$\mathrm{M}_{\rm Ch}$ scenario with a relatively high $\rho_{\rm c}$, which naturally increases neutronization in the central regions, may also explain the observed Cr/Fe, Mn/Fe, and Ni/Fe mass ratios.
However, the most neutronized NSE ejecta can also be enriched in $^{50}$Ti and $^{54}$Cr, and such an extreme Cr and Ti signature is not supported by the present observations.
Thus, a high-$\rho_{\rm c}$ progenitor remains viable if the inner IGE-rich portions have not yet been fully shocked, which is plausible for a young remnant.
For instance, \citet{katsuda2015} estimated the mass of unshocked IGE ejecta to be $\sim0.13\,M_{\odot}$ for Kepler's SNR.
If future observations reveal line features from more neutronized ejecta in deeper layers, such as Ti K$\alpha$ emission or strong localized low-ionization Cr K$\alpha$ emission, they could indicate ejecta rich in Ti and Cr, similar to the strongly neutronized material found in 3C~397 (e.g., \cite{ohshiro2021a,nakajima2026}) and could therefore provide additional support for higher-$\rho_{\rm c}$ progenitors.
The observed ${\rm Ni/Fe}$ ratio, which is consistent with solar, does not exclude moderately supersolar metallicities but might disfavor extremely metal-rich progenitors (e.g., $Z\gtrsim 3Z_{\odot}$).
However, the interpretation of ${\rm Ni/Fe}$ requires caution because the Ni abundance inferred from X-ray spectra can be sensitive to plasma codes and atomic data (e.g., \cite{plucinsky2025}), and a possible Ni K$\alpha$ contribution from the IME-rich component adds uncertainty in our fits.
Because the CD scenario is typically associated with near- or super-$\mathrm{M}_{\rm Ch}$ explosions, our results do not disfavor the scenario.

Overall, our results suggest that the observed supersolar ${\rm Mn/Fe}$ ratio can be explained by a sufficiently high central density ($\rho_{\rm c}\gtrsim 3\times 10^{9}\ {\rm g\ cm^{-3}}$), possibly aided by a moderately enhanced progenitor metallicity ($Z\gtrsim 1 Z_{\odot}$). The current abundance pattern, with no evidence for an extreme Cr enhancement or a significant Ti signature, suggests that the most neutronized innermost material, if present, is not yet dominant.
The ${\rm Ni/Fe}$ ratio, which is consistent with solar, might disfavor extremely metal-rich progenitors (e.g., $Z\gtrsim 3Z_{\odot}$), although this constraint may be affected by plasma-code and atomic-data uncertainties in the inferred Ni abundance.

\FloatBarrier
\section{Summary}
During the PV phase in 2024, Resolve aboard XRISM observed Kepler's SNR with a combined net exposure of 142~ks.
In the 5--8~keV band, Resolve measured Cr~K$\alpha$, Mn~K$\alpha$, Fe~K$\alpha$ and K$\beta$, and Ni~K$\alpha$ emission lines, with centroid energies that are characteristic of low-ionization ions.
Diagnostics based on the Fe~K$\alpha$ and Fe~K$\beta$ lines indicate a low ionization state, implying an ionization timescale of \(\lesssim 1\times10^{10}\,\mathrm{cm^{-3}\,s}\) for the Fe-peak plasma.
The 1.7--12~keV spectrum is well reproduced by a non-thermal continuum and two NEI plasma components with distinct ionization states, namely a more highly ionized IME-rich plasma and a low-ionization IGE-rich plasma.
The logarithmic IGE mass ratios obtained from the low-ionization IGE-rich component in Model A are \([\mathrm{Cr}/\mathrm{Fe}] = -0.23^{+0.21}_{-0.40}\), \([\mathrm{Mn}/\mathrm{Fe}] = 0.35^{+0.12}_{-0.15}\), and \([\mathrm{Ni}/\mathrm{Fe}] = 0.02^{+0.09}_{-0.11}\).

The combination of supersolar Mn/Fe and Cr/Fe consistent with or below solar disfavors some sub-$\mathrm{M}_{\rm Ch}$ He-shell detonation and double-detonation models that predict Cr/Fe comparable to or higher than Mn/Fe, and instead supports a near-$\mathrm{M}_{\rm Ch}$ delayed-detonation interpretation.
Some sub-$\mathrm{M}_{\rm Ch}$ pure CO detonation cases with $Z=3.5\,Z_{\odot}$ can reach the observed Mn/Fe range, but the Resolve Mn~K$\alpha$ centroid ties Mn to the low-ionization IGE-rich component and is not naturally explained if the Mn-rich ejecta share the higher ionization state of the IME-rich plasma.
Comparison with six near-$\mathrm{M}_{\rm Ch}$ delayed-detonation parameter sets, computed for $\rho_{\rm c}=1\times10^{9}$, $3\times10^{9}$, and $5\times10^{9}\,\mathrm{g\,cm^{-3}}$ and $Z=1Z_{\odot}$ and $3\,Z_{\odot}$, shows that, in most of these parameter sets, ejecta portions with representative $Y_e\simeq0.497$ are consistent with the observed Cr/Fe, Mn/Fe, and Ni/Fe ratios, although such portions account for less than 10\% of the total ejecta mass in each parameter set.
In the $\rho_{\rm c}=1\times10^{9}\,\mathrm{g\,cm^{-3}}$ cases, the ejecta that can approach the observed ratios are limited to the inner groups and would need to dominate the observed IGE-rich component, whereas some models with $\rho_{\rm c}\sim3$--$5\times10^{9}\,\mathrm{g\,cm^{-3}}$ can broadly reproduce these ratios at $Z\sim 1Z_{\odot}$, and potentially at moderately supersolar metallicities, without requiring the most neutronized innermost ejecta to dominate the observed emission.
The Ni/Fe ratio, which is consistent with solar, may disfavor extremely metal-rich progenitors, although this constraint may be affected by plasma-code and atomic-data uncertainties and by a possible Ni~K$\alpha$ contribution from the IME-rich component.
The absence of a significant Ti~K$\alpha$ signature or extreme Cr enhancement suggests that the most neutronized innermost material, if present, is not yet dominant.
If future observations reveal line features from more neutronized ejecta in deeper layers, such as Ti~K$\alpha$ emission or strong localized low-ionization Cr~K$\alpha$ emission, they could provide additional support for higher-$\rho_{\rm c}$ progenitors.

\section*{Funding}
This work was supported by the JSPS Core-to-Core Program (grant number: JPJSCCA20220002), and by the Japan Society for the Promotion of Science Grants-in-Aid for Scientific Research (KAKENHI) Grant Numbers JP24K17105 (YK), JP23K20862 (SK and YT), JP23K20850 (KM), JP26K17204 (YO), and JP23K25907 (AB).
YO acknowledges support from the Special Postdoctoral Researchers Program in RIKEN.
SCL acknowledges support by the National Science Foundation under Grant AST-2316807.

\begin{ack}
We thank the anonymous referee for helpful comments and suggestions that improved the clarity of the manuscript.
The authors are grateful to all members involved in acquiring and processing the data used in this work.
This research has made use of software provided by the High Energy Astrophysics Science Archive Research Center (HEASARC), which is a service of the Astrophysics Science Division at NASA/GSFC.
This research has made use of Chandra X-ray Observatory data obtained from the Chandra Data Archive and software provided by the Chandra X-ray Center (CXC) in the application package CIAO.
We used ChatGPT (OpenAI, GPT-6) to support language editing, structural editing, and data analysis.
The authors reviewed all AI-assisted content.
\end{ack}

\appendix
\section{Comparison of Fe K$\alpha$ centroid energies and line fluxes}
\label{app:fe_ka_flux}

\begin{table*}
  \tbl{Comparison of Fe K$\alpha$ centroid energies and line fluxes}{%
  \begingroup
  \scriptsize
  \setlength{\tabcolsep}{3pt}
  \newcommand{\frel}[2]{\begin{tabular}[c]{@{}c@{}}#1\\[2pt]{\tiny (#2)}\end{tabular}}
  \newcommand{\refcell}[1]{\begin{tabular}[t]{@{}l@{}}\authorcite{#1}\\(\yearcite{#1})\end{tabular}}
  \begin{tabular}{llcccccc}
  \hline
  \multirow{2}{*}{Reference} & \multirow{2}{*}{\begin{tabular}[c]{@{}l@{}}Instrument\\(Region)\end{tabular}} & \(E_{\rm FeK\alpha}\) & \(F_{\rm CrK\alpha}\) & \(F_{\rm MnK\alpha}\) & \(F_{\rm FeK\alpha}\) & \(F_{\rm FeK\beta}\) & \(F_{\rm NiK\alpha}\)\\
            &                     & [keV] & \multicolumn{5}{c}{\begin{tabular}[c]{@{}c@{}}\([10^{-6}\ {\rm ph\ cm^{-2}\ s^{-1}}]\)\\[-1pt]{\tiny \((F_{\rm line}/F_{\rm FeK\alpha})\)}\footnotemark[$*$]\end{tabular}}\\
  \hline
  \refcell{smith1989} & \begin{tabular}[t]{@{}l@{}}EXOSAT/ME\\(whole remnant)\end{tabular} & \(6.47^{+0.12}_{-0.14}\)\footnotemark[$\dag$] & -- & -- & -- & -- & --\\
  \refcell{hatsukade1990} & \begin{tabular}[t]{@{}l@{}}Ginga/LAC\\(whole remnant)\end{tabular} & \(6.48\pm0.07\)\footnotemark[$\dag$] & -- & -- & -- & -- & --\\
  \refcell{kinugasa1999} & \begin{tabular}[t]{@{}l@{}}ASCA/SIS\\(3\arcmin\ radius)\end{tabular} & \(6.459\pm0.013\) & -- & -- & -- & -- & --\\
  \refcell{yang2009}\footnotemark[$\ddag$] & \begin{tabular}[t]{@{}l@{}}Chandra/ACIS-S\\(almost entire source region)\end{tabular} & \(6.443^{+0.001}_{-0.002}\) & \frel{\(3.0^{+1.4}_{-1.2}\)}{\(0.008\pm0.004\)} & -- & \frel{\(361^{+5}_{-4}\)}{\(1\)} & -- & --\\
  \refcell{yang2013}\footnotemark[$\ddag$] & \begin{tabular}[t]{@{}l@{}}Suzaku/XIS\\(almost entire SNR)\end{tabular} & \(6.448\pm0.001\) & \frel{\(5.0^{+0.8}_{-1.0}\)}{\(0.013\pm0.003\)} & \frel{\(2.7^{+1.8}_{-0.2}\)}{\(0.007\pm0.005\)} & \frel{\(399.0^{+2.0}_{-4.0}\)}{\(1\)} & -- & --\\
  \refcell{park2013}\footnotemark[$\ddag$] & \begin{tabular}[t]{@{}l@{}}Suzaku/XIS\\(whole SNR, 4\arcmin\ radius)\end{tabular} & \(6.449\pm0.0008\) & \frel{\(8.31\pm1.20\)}{\(0.023\pm0.003\)} & \frel{\(4.99\pm1.16\)}{\(0.014\pm0.003\)} & \frel{\(365.91\pm2.78\)}{\(1\)} & \frel{\(9.92\pm1.24\)}{\(0.027\pm0.003\)} & \frel{\(11.18\pm1.88\)}{\(0.031\pm0.005\)}\\
  \refcell{yamaguchi2014b}\footnotemark[$\S$] & \begin{tabular}[t]{@{}l@{}}Suzaku/XIS\\(entire X-ray-emitting region)\end{tabular} & \(6.438\pm0.001\) & -- & -- & \frel{\(346\pm2\)}{\(1\)} & -- & --\\
  This work\footnotemark[$\dag\dag$] & \begin{tabular}[t]{@{}l@{}}Chandra/ACIS-S\\(Resolve FoV)\end{tabular} & \(6.443\pm0.001\) & \frel{\(4.1\pm1.6\)}{\(0.012\pm0.005\)} & \frel{\(<2.9\)}{\(<0.009\)} & \frel{\(331.6\pm4.8\)}{\(1\)} & \frel{\(11.3\pm3.7\)}{\(0.03\pm0.01\)} & \frel{\(17.1\pm5.7\)}{\(0.05\pm0.02\)}\\
  This work\footnotemark[$\dag\dag$] & \begin{tabular}[t]{@{}l@{}}Xtend\\(Resolve FoV)\end{tabular} & \(6.434\pm0.002\) & \frel{\(8.6\pm3.3\)}{\(0.03\pm0.01\)} & \frel{\(3.5\pm2.7\)}{\(0.012\pm0.009\)} & \frel{\(293.0\pm6.3\)}{\(1\)} & \frel{\(9.5\pm2.9\)}{\(0.03\pm0.01\)} & \frel{\(8.4\pm2.8\)}{\(0.03\pm0.01\)}\\
  This work\footnotemark[$\dag\dag$] & \begin{tabular}[t]{@{}l@{}}Xtend\\(whole remnant)\end{tabular} & \(6.433\pm0.002\) & \frel{\(8.0\pm3.6\)}{\(0.02\pm0.01\)} & \frel{\(4.5\pm2.9\)}{\(0.014\pm0.009\)} & \frel{\(329.0\pm6.6\)}{\(1\)} & \frel{\(13.0\pm3.1\)}{\(0.04\pm0.01\)} & \frel{\(10.7\pm3.0\)}{\(0.032\pm0.009\)}\\
  This work\footnotemark[$\dag\dag$] & \begin{tabular}[t]{@{}l@{}}Resolve\\(Resolve FoV)\end{tabular} & \(6.436\pm0.002\) & \frel{\(4.1\pm2.8\)}{\(0.013\pm0.009\)} & \frel{\(7.3\pm2.6\)}{\(0.023\pm0.008\)} & \frel{\(318.5\pm6.9\)}{\(1\)} & \frel{\(8.1\pm2.3\)}{\(0.026\pm0.007\)} & \frel{\(9.4\pm2.3\)}{\(0.030\pm0.007\)}\\
  \hline
  \end{tabular}
  \endgroup}
  \begin{tabnote}
  \footnotesize
  \footnotemark[$*$] Flux ratios relative to Fe K$\alpha$, with errors propagated from the line and Fe K$\alpha$ flux uncertainties.
  \footnotemark[$\dag$] The EXOSAT/ME and Ginga/LAC values are from Table~2 of Kinugasa and Tsunemi (\yearcite{kinugasa1999}).
  \footnotemark[$\ddag$] The \citet{yang2009}, \citet{yang2013}, and \citet{park2013} values are from Table~2 of the respective papers.
  \footnotemark[$\S$] The \citet{yamaguchi2014b} values are from Table~1 of that paper.
  \footnotemark[$\dag\dag$] Quoted errors are statistical 90\% confidence intervals only.
  \end{tabnote}
  \label{tab:fe_ka_flux_comparison}
\end{table*}

Table~\ref{tab:fe_ka_flux_comparison} summarizes published Fe K$\alpha$ centroid energies and K-shell line photon fluxes for Kepler's SNR, together with measurements derived in this work.
Although the spatially integrated Fe K$\alpha$ blend is slightly skewed toward the high-energy side, it can be approximated by a single Gaussian even in the high-resolution Resolve spectrum.
The Resolve Fe K$\alpha$ centroid is broadly comparable to previous Fe K$\alpha$ blend centroids.
The Xtend and Chandra/ACIS-S analyses are included only as reference comparisons\footnote{The Chandra spectra used in this work were extracted from ObsIDs 6714--6718 using CIAO 4.17.0 \citep{fruscione2026} with CALDB 4.12.0.};
the Xtend measurements are based on the merged spectra despite the systematic gain differences noted in Section~2.
The photon-flux ratios of the weaker K-shell lines are broadly comparable across these measurements, although the Mn K$\alpha$ ratio relative to Fe K$\alpha$ tends to be higher in the Resolve measurement.
Because the Mn K$\alpha$ line lies close to the Fe K$\alpha$ blend, the low-energy tail of the CCD response might affect the inferred Mn K$\alpha$ flux.
The Xtend Cr K$\alpha$ flux is nearly unchanged between the Resolve FoV and the whole remnant because the contribution from outside the FoV is small, and tends to be somewhat higher than that measured with Resolve.
Previous studies of Kepler's SNR have reported that flux measurements of weak lines such as Cr K$\alpha$ in CCD spectra can be sensitive to the treatment of the background and continuum \citep{park2013}.

\section{Line-width measurements}
\label{app:line_widths}

The line width inferred for the IGE-rich component of Kepler's SNR using Model A, \(\sigma_v\simeq3800\pm100\ {\rm km\,s^{-1}}\), is larger than the Resolve line widths measured for other SNRs during the PV phase, including \(\sigma_v\sim1670\ {\rm km\,s^{-1}}\) for the Fe He$\alpha$ complex in N~132D, \(\sigma_v\approx220\pm90\ {\rm km\,s^{-1}}\) for W49B if the Fe He$\alpha$ broadening is fully attributed to kinematic origins, and \(\sigma_v\sim2000\)--\(3000\ {\rm km\,s^{-1}}\) for spatially resolved central Fe~K emission in Cas~A \citep{xrismcollaboration2024,xrismcollaboration2025w49b,bamba2025}.

Phenomenologically, single-Gaussian fits to the Fe K$\alpha$ blend and Si XIII He$\alpha$ in the spatially integrated Resolve spectrum give Gaussian widths of \(82\pm2\) and \(19\pm1\)~eV, respectively.
Several effects can contribute to the observed widths, including atomic line complexes, ionization-state mixtures, unresolved velocity structure, ion thermal broadening, and turbulence. The NEI models already include the atomic line complexes for the fitted temperature and ionization state.

In a low-\(\tau\) plasma such as the IGE-rich component inferred here, the Fe K$\alpha$ emissivity arises mainly from K$\alpha$ blends of low-ionization charge states \(q=14\)--\(17\), and the unbroadened emission remains concentrated around 6.42--6.45~keV rather than being spread over the full observed width. The plane-parallel shock description in Model B introduces a post-shock distribution of \(\tau\) for a single plasma component, but in this low-\(\tau\) regime it produces a similar intrinsic Fe K$\alpha$ blend and does not by itself account for the observed width. Gaussian fits to the nine \(2\times2\)-pixel spectra give an average Fe K$\alpha$ centroid of \(6.4380\)~keV, with centroid offsets from the spatially integrated value ranging from \(-17\) to \(+14\)~eV. The Gaussian widths obtained from these fits range over \(\sigma=66\)--\(93\)~eV. Thus, the variation of the centroid among the \(2\times2\)-pixel regions on the plane of the sky is smaller than the width measured in each region, indicating that substantial broadening is already present within individual regions. This comparison does not account for spatial-spectral mixing mainly caused by the Resolve point-spread function. Chandra observations reported redshifted and blueshifted Fe-ejecta velocities of \(\sim2000\) and \(\sim3000\ {\rm km\,s^{-1}}\), respectively, indicating that Doppler velocities contribute to the observed Fe K$\alpha$ broadening \citep{kasuga2018}.

If attributed entirely to line-of-sight velocity dispersion, the fitted \(\sigma_v\) values give upper limits on the unresolved velocity dispersions of the IME-rich and IGE-rich plasmas. Alternatively, if attributed entirely to ion thermal broadening, \(kT_i=m_i\sigma_v^2\) gives upper limits on representative ion temperatures of \(kT_i\simeq1.7\)~MeV for Si and \(kT_i\simeq8.3\)~MeV for Fe in Model A.

As shown in Table~\ref{tab:fe_ka_flux_comparison}, the Fe K$\alpha$ centroid energy has remained consistent within the quoted uncertainties from the Ginga/LAC observation on 1987 March 31 to the first XRISM/Resolve observation on 2024 February 17. This time difference is 36.9 yr, or \(1.16\times10^{9}\) s, corresponding to about 9\% of the age of Kepler's SNR. The corresponding ionization-timescale increment, \(n_e\Delta t=1.16\times10^{9}(n_e/1\ {\rm cm^{-3}})\ {\rm cm^{-3}\,s}\), may be non-negligible relative to the inferred \(n_e t\) or \(\tau_{\mathrm{u}}\) values of \(10^{9}\)--\(10^{10}\ {\rm cm^{-3}\,s}\). Given that Fe K$\alpha$ emission was already prominent in the Ginga spectrum, the low ionization state inferred here and the absence of a significant centroid shift constrain rapid ionization evolution over this interval. Combined with precise line-width information from Resolve, which encodes both the kinematics and shock-heating history of the IME-rich and IGE-rich plasmas, previous and current measurements of prominent X-ray lines over such a long time interval may provide useful constraints on physical spectral-evolution models of young Type Ia remnants with known explosion dates, and thereby on their progenitor systems and explosion scenarios.

\bibliography{references}





\end{document}